\documentclass[aps,reprint,superscriptaddress,floatfix,showpacs,prl]{revtex4-2} %

\usepackage[unicode=true,breaklinks=true,colorlinks=true]{hyperref}

\usepackage{graphicx}
\usepackage{amsmath}
\usepackage{amssymb}
\usepackage{amsfonts}
\usepackage{appendix}
\usepackage{newtxtext}
\usepackage{newtxmath}
\usepackage[all]{hypcap}
\usepackage{natbib}
\usepackage{multirow}
\usepackage{booktabs}
\usepackage{bbold}
\usepackage{bm}
\usepackage{bbm}
\usepackage[dvipsnames]{xcolor}
\usepackage{physics}
\usepackage{comment}
\usepackage[export]{adjustbox}
\usepackage{orcidlink}
\usepackage{float}
\usepackage{pifont}

\newcommand{\xmark}{\ding{55}}

\hypersetup{
    colorlinks=true,        
    urlcolor=darkgray,      
    citecolor=BrickRed,      
    linkcolor=RoyalPurple,     
    breaklinks=true         
}

\begin{document}
\title{Efficient quantum control of the intrinsic nuclear spin in an NV-NV pair in diamond}
\author{Roberto Sailer\,\orcidlink{0009-0005-9039-9426}}
\thanks{Contact / First Author: roberto.sailer@uni-ulm.de}
\affiliation{Institute for Quantum Optics, 
Universit\"{a}t Ulm, Albert-Einstein-Allee 11, 89081 Ulm, Germany.}
\affiliation{Center for Integrated Quantum Science and Technology, 
Albert-Einstein-Allee 11, 89081 Ulm, Germany.}
\author{Jingfu Zhang\,\orcidlink{0000-0002-5168-5885}}
\affiliation{Institute for Quantum Optics, 
Universit\"{a}t Ulm, Albert-Einstein-Allee 11, 89081 Ulm, Germany.}
\author{Genko Genov\,\orcidlink{0000-0002-4538-6686}}
\affiliation{Institute for Quantum Optics, 
Universit\"{a}t Ulm, Albert-Einstein-Allee 11, 89081 Ulm, Germany.}
\author{Tobias Spohn\,\orcidlink{0000-0001-8481-5044}}
\affiliation{Institute for Quantum Optics, 
Universit\"{a}t Ulm, Albert-Einstein-Allee 11, 89081 Ulm, Germany.}

\author{Shinobu Onoda\,\orcidlink{0000-0003-1425-0708}}
\affiliation{Takasaki Advanced Radiation Research Institute, National Institutes for Quantum Science
and Technology (QST), Takasaki, Gunma 370-1292, Japan}

\author{Fedor Jelezko\,\orcidlink{0000-0001-5759-3917}}
\affiliation{Institute for Quantum Optics, 
Universit\"{a}t Ulm, Albert-Einstein-Allee 11, 89081 Ulm, Germany.}
\affiliation{Center for Integrated Quantum Science and Technology, 
Albert-Einstein-Allee 11, 89081 Ulm, Germany.}

\begin{abstract}
Nitrogen-vacancy (NV) centers in diamond are a promising platform for quantum technologies with the potential to construct large hybrid quantum registers. Scalability while maintaining high fidelity of operations requires efficient controls of both NV electron spins and their surrounding nuclear spins. In this work we propose and implement a general and efficient quantum control protocol based on the indirect manipulation of an intrinsic nuclear spin ($^{15}\mathrm{N}$) in an NV-NV pair by applying microwave pulses to one of the NV centers. With this scheme we implement a set of fundamental experiments such as measuring the nuclear free induction decay, polarizing the nuclear spin, 
selectively turning on and off interactions, and performing two-qubit electron gates by decoupling the intrinsic nuclear spins. The protocol is an essential step towards scalable diamond quantum processors that support error-corrected operation of logical qubits, and is applicable to other hybrid systems. 

\end{abstract}

\date{\today}
\maketitle

{\it Introduction.--}
Quantum technologies have attracted considerable interest recently due to their promising applications for quantum sensing \cite{RevModPhys.89.035002}, quantum communication \cite{kimble2008quantum}, and quantum computing \cite{nielsen}, with the latter offering advantages over classical computers in solving certain computationally challenging problems \cite{arute2019quantum}. 
The negatively charged nitrogen-vacancy (NV) centers in diamond are a promising platform for various quantum technologies \cite{reyes2025quantum,kumar2026instruction,childress2006fault,pezzagna2021quantum,PhysRevLett.117.130502,Suter201750}, particularly for quantum sensing and quantum registers in ambient conditions.
The NV center comprises an electron spin ($S=1$), coupled to an intrinsic nitrogen nuclear spin, which could be $^{14}\mathrm{N}$ or $^{15}\mathrm{N}$ \cite{doherty2013nitrogen}. The electron spin can be initialized optically and manipulated by microwave (MW) fields, e.g., allowing for single qubit gates with durations of a few tens of nanoseconds. The nuclear spins, including the nitrogen or the nearby $^{13}$C nuclear spins have long coherence times and can act as quantum memories  
\cite{Abobeih2022,vanriggelen2026highfidelitytwoqubitgates7qubit,spohn2025quantum}. 
The nuclear spins can be adressed by NV electron spins and create qubit resources for scaling quantum registers \cite{unden2016quantum,Taminiau2014, PhysRevA.76.032326,hegde2020efficient}.
Although the electron spin of one NV can couple to multiple nuclear qubits, selectively addressing more than ten remains a challenge \cite{PhysRevX.9.031045}. One approach for further scaling is to use coupled NVs \cite{PhysRevX.15.021069,nielsen,spohn2025quantum,Rovny2025, Zhou2025}.  
In controlling the NV-NV pairs, one strategy to address the individual electron spin in one NV-NV pair is to utilize distinct Zeeman splittings of each NV if the two NVs have different orientations \cite{PhysRevX.15.021069}.  
In this case at least one NV is misaligned in the static magnetic field  $\vec{B}$. Misalignment is challenging to the initialization and control of NV centers, so experiments are usually performed at relatively low fields,  e.g., $|\vec{B}|< 100$ G \cite{Neumann2010,PhysRevX.15.021069,Dolde2014}. 

However, the intrinsic nitrogen nuclear spin is typically in an unpolarized state at such magnetic fields \cite{jacques2009dynamic}, resulting in reduced gate fidelity in NV-NV pairs \cite{PhysRevX.15.021069}.
Therefore, polarizing the nuclear spins and improving their control is a crucial step towards using them as memory qubits, enhancing fidelity, and scaling quantum registers. In addition, the widely-used dynamical decoupling (DD) sequences\cite{souza2012robust,RevModPhys.88.041001}, e.g., XY8 sequence, cannot always decouple the interaction with the intrinsic nitrogen spins in the case of misaligned fields \cite{Taminiau2014,Lantano2025unlockingheisenberg,PhysRevA.101.032347,PhysRevX.15.021069}. 
One can circumvent this challenge by carefully choosing the delay time between the DD pulses and adjusting the number of sequence repetitions \cite{PhysRevX.15.021069}. However, this approach is not universal and applying more DD pulses often induces additional errors.\\
In this Letter we propose and demonstrate a protocol adressing these problems by implementing  efficient and universal indirect control of the $^{15}\mathrm{N}$ spin by applying MW pulses on the NV electron spins only \cite{PhysRevA.76.032326,PhysRevA.78.010303,Taminiau2014,hegde2020efficient,PhysRevApplied.12.064047}. We utilize that a misaligned maghnetic field induces different orientations of the $^{15}\mathrm{N}$ spin quantization axis, depending on the NV electron spin state \cite{Buergler2023,shim2013characterizationhyperfineinteractionsingle,PhysRevB.94.060101}.
In this way, we avoid the use of the typically slow direct radio-frequency control of the $^{15}\mathrm{N}$ spin, due to the three orders of magnitude smaller gyromagnetic ratio of the nuclear spins compared to the electron spins.
To demonstrate our approach, we implement experimentally a set of fundamental operations on the $^{15}\mathrm{N}$ nuclear spin, including polarization transfer from the electron spin, creating and detecting coherence to observe nuclear spin free induction decay (FID) and spin-echo. Each operation requires only a few rectangular MW pulses. Based on these basic operations we polarize the nuclear spin and demonstrate NV-NV electron spin coupling with embedded decoupling of the $^{15}\mathrm{N}$ nuclear spin, which is essential for efficient two-qubit gates and scaling.

\begin{figure}[t]
\centering{}\includegraphics[width=1\columnwidth]{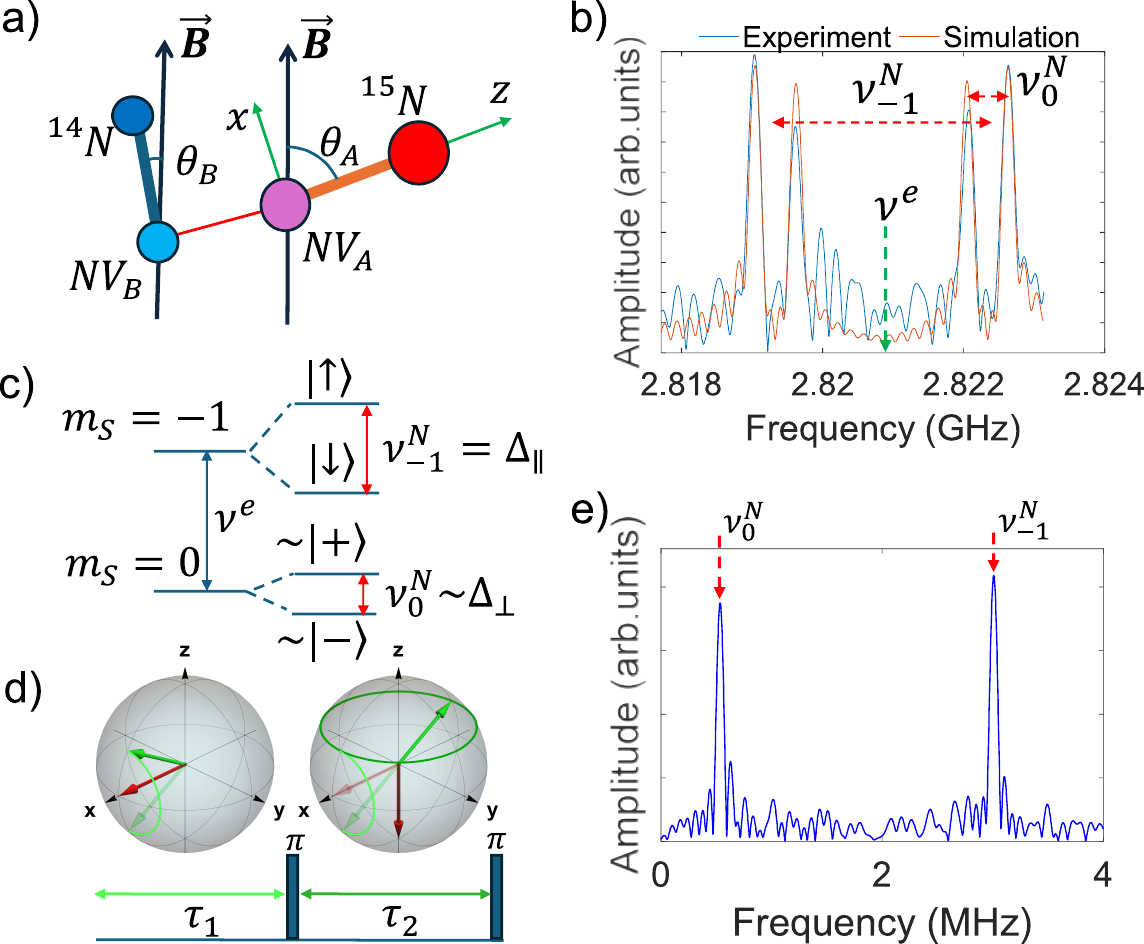}
\caption{(a) Schematic of the structure for an NV-NV pair in the static magnetic field $\vec{B}$, with a frame illustrated for NV$_A$. The misalignments between NV$_A$ and NV$_B$ can be measured from ODMR experiments \protect\cite{Chen_2013,balasubramanian2008nanoscale}. The measured values for $\vec{B}$, $\theta_A$ and $\theta_B$ are listed in Table \ref{EM:tab:2pairs}.  (b) The electron spectra obtained by a Ramsey experiment on the NV$_A$ electron spin \protect\cite{Suter201750}. (c) Energy diagram of the NV$_A$ and $^{15}\mathrm{N}$, where $|\pm\rangle=(\pm|\uparrow\rangle + |\downarrow\rangle)/\sqrt{2}$. 
(d) Example pulse sequence performing a $\pi_y$ rotation of the $^{15}\mathrm{N}$ nuclear spin with indirect control via the NV$_A$ electron spin. The evolution of the nuclear spin on its Bloch sphere is illustrated for each free evolution time. 
The green/red semi-transparent (solid) arrow shows the Bloch vector/normalized torque vector of the nuclear spin at the beginning (end of the respective time period) of the sequence. 
(e) The spectrum obtained from the FID of $^{15}\mathrm{N}$ where the peaks indicate the nuclear magnetic resonance transitions (see text). \label{figFID}}
\end{figure}

{ \it System.--}
We use two NV-NV pairs, denoted as pair 1 and 2, to demonstrate our experiments, which are performed at room temperature. 
In Fig. \ref{figFID} (a), we illustrate the structure of an NV-NV pair, consisting of different intrinsic nuclear isotopes: $^{15}\mathrm{N}$ and $^{14}\mathrm{N}$, where we label the respective NV centers as NV$_A$ and NV$_B$.  
In Fig. \ref{figFID} (b) we show the electron spectrum obtained from the Ramsey experiment of NV$_A$ \cite{Suter201750}. For analyzing the spectrum we introduce a rotating frame with the transform $ U_T(t)=e^{-i2\pi \nu^e t s_z}$, with $\nu^e$ denoting the transition frequency between states $m_s=0$ and $m_s=-1$ in Fig. \ref{figFID} (c) and $s_z$ as a pseudo-spin 1/2 operator defined by  
\begin{align}
    &s_z\ket{0} =(1/2)\ket{0} \nonumber\\
    &s_z|-1\rangle =(-1/2)\ket{-1},\label{eq:s_z_op}
\end{align}
where $|0\rangle (|-1\rangle)$ denotes the electron state $m_S=0$ ($m_S=-1)$.
Then, we apply Van Vleck perturbation theory \cite{Buergler2023,shim2013characterizationhyperfineinteractionsingle,PhysRevB.94.060101} to obtain the block-diagonal effective Hamiltonian (see \cite{Supplemental}, sec.  \textcolor{blue}{SM.II.B} and \textcolor{blue}{SM.II.C})
\begin{equation}
    H_{\mathrm{NV}_A,^{15}\mathrm{N}}/(2\pi)= \ket{0}\bra{0}(\Delta_{\perp} I_x - \nu^N_z I_z) + \ket{-1} \bra{-1} \Delta_{\parallel}I_z, \label{ham15N}
\end{equation}
where $\nu^N_z =\gamma_{^{15}\mathrm{N}}B\cos(\theta_A)$, $\Delta_{\perp}\approx2\gamma_e B\sin(\theta_A)A_{\perp}/D$ with $\nu^N_z\ll \Delta_{\perp}$ in our case, 
and $\Delta_{\parallel}\approx A_{\parallel}$ (see Table \ref{EM:tab:2pairs}); $A_{\perp}=3.65$ MHz and $A_{\parallel}=3.01$ MHz  denote the components of the hyperfine tensor between NV$_A$ and ${^{15}\mathrm{N}}$ \cite{doherty2013nitrogen}. $I_{x,z}$ are spin operators for $^{15}\mathrm{N}$ with $\ket{\uparrow}$ and $\ket{\downarrow}$ as eigenstates of $I_z$. In Fig. \ref{figFID}(c) we show the relevant energy diagram with parameters in Table \ref{EM:tab:2pairs}.
By fitting the spectrum, we estimate $\Delta_{\perp}$ and $ \Delta_{\parallel}$, which match the theoretical predictions. 
The eigenstates of $H_{\mathrm{NV}_A,^{15}\mathrm{N}}$ are $\ket{0,g_-}$,  $\ket{0,g_+}$, $\ket{-1,\uparrow}$, $\ket{-1,\downarrow}$ with 
\begin{align}
    &\ket{g_+} =  \ket{\uparrow} \sin(\theta/2) +\ket{\downarrow}\cos(\theta/2)\nonumber\\
    &\ket{g_-} =  -\ket{\uparrow} \cos(\theta/2)+ \ket{\downarrow}\sin(\theta/2)
\end{align}
where $\theta$ denotes the quantization angle of $^{15}\mathrm{N}$ in the electron state $|0\rangle$ and 
\begin{equation}
    \tan (\theta)= \Delta_{\perp}/\nu^N_z=[2\gamma_{e} A_{\perp,^{15}\mathrm{N}}/(\gamma_{^{15}\mathrm{N}}D)]\tan(\theta_A)\label{eq:quant_angl}.
\end{equation} 
Hamiltonian \eqref{ham15N} shows that the nuclear dynamics is dependent on the NV electron spin state. Thus, one can implement universal quantum control of $^{15}\mathrm{N}$ nuclear spin by using only MW control fields that affect the NV$_A$ electron spin, combined with free evolution. The method is applicable for any $\theta$ but the control efficiency is maximized when $\theta\rightarrow 90 ^{\circ}$ \cite{PhysRevA.76.032326,PhysRevApplied.12.064047}.
From Eq. \eqref{eq:quant_angl} we can see that $\tan(\theta)$ is enhanced by the factor $\approx 16.3$ from  $\tan(\theta_A)$\cite{Supplemental}. Therefore it is convenient to get sufficient $\theta$ for improving the control efficiency. 
Specifically, $\theta\approx89^\circ (87^\circ)$ for NV-NV pair 1 (pair 2), as shown in Table \ref{EM:tab:2pairs},  so  $\ket{g_{\pm}} \approx (\pm\ket{\uparrow} + \ket{\downarrow})/\sqrt{2}$.

In Fig. \ref{figFID} (d) we show an example by generating a $\pi$ rotation around the $y$ axis (denoted as $\pi_y$) for nuclear spin in the Bloch sphere, which refocuses the evolution of the effective Hamiltonian in Eq. \eqref{ham15N} with the following sequence: (i) start with free evolution for $\tau_1=\pi/\Delta_{\perp}$, which produces a $\pi_x$ rotation on the nuclear spin if the NV$_A$ electron spin is initially in $|0\rangle$ (as $\Delta_\perp \gg \nu_z$), then (ii) apply a microwave $\pi$ pulse on the NV$_A$ electron spin, flipping its state. The flip should be fast enough (Rabi frequency $\gg |\Delta_{\parallel}|,|\Delta_{\perp}|$), so that the nuclear spin remains unchanged. (iii) free evolution for time $\tau_2=5\pi/\Delta_{||}\approx \tau_1$ (for NV-NV pair 1), which produces a $5\pi_z$ rotation on the nuclear spin, and then (iv) a second microwave $\pi$ pulse on the NV$_A$ electron spin to bring it back to its initial state. The condition $\tau_1\approx \tau_2$ is required for the $\pi_y$ rotation to work for any initial state of the NV$_A$ electron spin. 
The resulting nuclear spin rotation has imperfect fidelity as $\Delta_{\parallel}\approx5\Delta_{\perp}$ is only loosely satisfied in the experiment (see Table \ref{EM:tab:2pairs}) but its performance can be improved by optimizing the positions and phases of the microwave $\pi$ pulses  (see  
End Matter for details). 

The precision of the parameters $\Delta_{\parallel}$ and $\Delta_{\perp}$ in Eq. (\ref{ham15N}), extracted from the spectrum in Fig. \ref{figFID}(b), is limited by the inverse of the dephasing time $T^{*e}_2$ of the electron spin, which is estimated as about 5 $\mu$s in the Ramsey experiment. However, this is sufficient for designing the optimal control pulse sequences for measuring its FID \cite{PhysRevApplied.12.064047}. The $^{15}\mathrm{N}$ transitions, measured from the spectrum via the FID allow  further precision improvement of $\Delta_{\parallel}$ and $\Delta_{\perp}$ up to several orders of magnitude, since the nuclear dephasing time $T^{*n}_2 \gg T^{*e}_2$ \cite{doi:10.1126/science.1220513,zhang2025extendingmeasuringdephasingtimes}.  In Fig. \ref{figFID} (e) we illustrate one measured spectrum, which features two resonance lines. We can obtain the values for  $\Delta_{\perp}$ and $\Delta_{\parallel}$ from the line positions, and they are listed in Table \ref{EM:tab:2pairs}. More FID experimental details and results are given in the End Matter, Figs. \ref{EM:figdiag} and \ref{EM:figdiag3}.

\begin{figure}[t]
\begin{centering} 
\includegraphics[width=0.95\columnwidth]{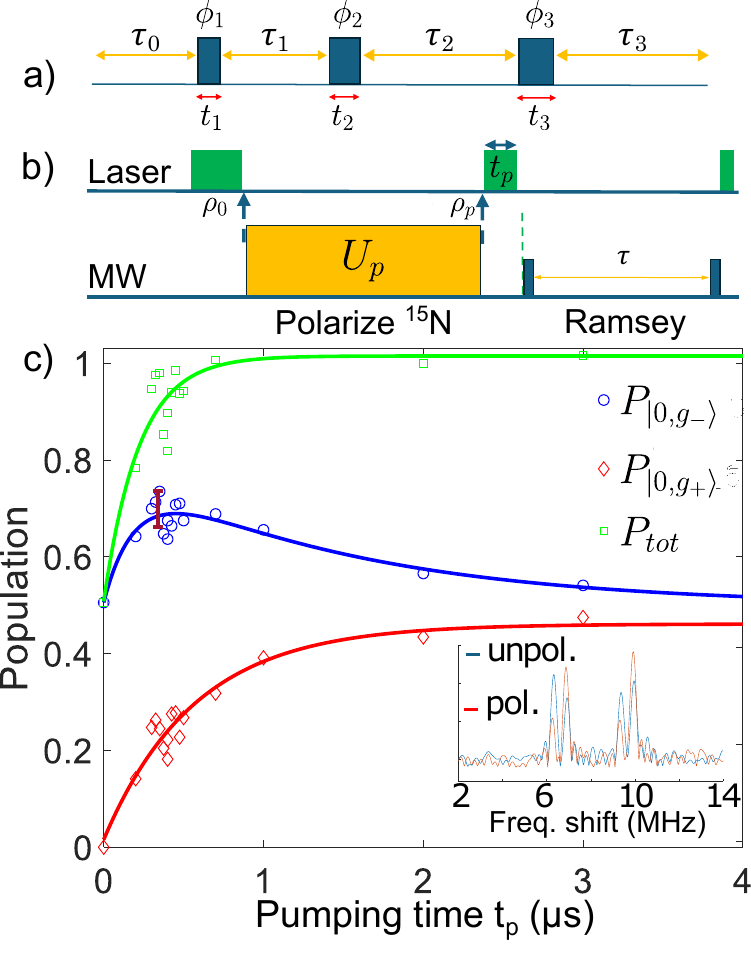} 
\par\end{centering}
\centering{}\caption{
(a) Scheme of the pulse sequence with a fixed amplitude to implement the optimal control to $^{15}\mathrm{N}$. Here $t_{k}$, $\phi_{k}$, with $k=1,2,3$, and  $\tau_{j}$, with $j=0,...,3$, denote the MW pulse durations, phases and
delays, respectively.
(b) Pulse sequence to polarize $^{15}\mathrm{N}$ and measure the polarization by a Ramsey experiment on the NV$_A$ electron spin, where $U_p$ creates $\rho_p$ in Eq. \eqref{rhop} from $\rho_0$.
The laser pulse with duration $t_p$ repolarizes NV$_A$. Then, we perform a Ramsey experiment on NV$_A$ in the states in the $m_s=0$ and $m_s=+1$ manifold to measure the populations of  states $|0,g_-\rangle$ and $|0,g_+\rangle$. (c) Experimental results, showing the populations $P_{|0,g_\pm\rangle}$ and $P_{tot}=P_{|0,g_+\rangle}+P_{|0,g_-\rangle}$ vs. laser duration $t_p$, where the data are normalized by the spectrum obtained from state $\rho_0$. The inset shows the measured spectra, obtained from the Fourier transform of the signal from the Ramsey experiment when the  $^{15}\mathrm{N}$ is unpolarized and polarized with $t_p=0.325$ $\mu$s. \label{Pul}}
\end{figure}

{\it Polarizing $^{15}\mathrm{N}$.--}
We first demonstrate the polarization of the $^{15}\mathrm{N}$ nuclear spin for pair 1 using the sequence in Fig. \ref{Pul}(b) and Table \ref{EM:tab:opt_params}, where the operation $U_p$ creates the state  
\begin{equation}
    \rho_p= U_p\rho_0 U^{\dagger}_p =(E_2/2)\otimes\ket{g_-} \bra{g_-}. \label{rhop}
\end{equation}
from $\rho_{0}=\ket{0} \bra{0} \otimes (E_2/2)$, where $E_2$ is a 2-dimensional identity operator. We realize $U_p$ by using the pulse sequence shown in Fig. \ref{Pul}(a) with parameters listed in Table \ref{EM:tab:opt_params}.  
After the polarization transfer by $U_p$, a laser pulse  with duration $t_p$ repolarizes the electron spin and the Ramsey experiment on the NV electron spin measures the populations $P_{\ket{0,g_\pm}}$ for the states $|0,g_\pm\rangle$ respectively (see \cite{Supplemental}, Fig. \textcolor{blue}{SM.8} and Fig. \textcolor{blue}{SM.9}).   
Fig. \ref{Pul}(c) shows the dependence of the populations $P_{|0,g_{\pm}\rangle}$  and $P_{tot}=P_{|0,g_+\rangle}+P_{|0,g_-\rangle}$ on the laser pulse duration $t_p$,
with more details about the analysis presented in sec. \textcolor{blue}{SM.V.E}. 
In Fig. \ref{Pul}(c), we find that $P_{|0,g_-\rangle}$ approaches the maximal value at $t_p\approx0.33$ $\mu$s, and we calculate the polarizations $p_N$ and $p_e$ for the nuclear and electron spins as  \cite{jacques2009dynamic}
\begin{eqnarray}
p_N &=&(P_{|0,g_-\rangle}-P_{|0,g_+\rangle})/(P_{|0,g_-\rangle}+P_{|0,g_+\rangle}) = 0.54 \nonumber \\ 
 p_e &= &2(P_{tot}-0.5)=0.81.
\end{eqnarray}\label{eq:pol}
The inset of Fig. \ref{Pul}(c) shows the measured Ramsey spectra when $^{15}\mathrm{N}$ is unpolarized  and  polarized  at $t_p=0.325$ $\mu$s. The effectiveness of nuclear polarization is mainly limited by the dephasing of the nuclear spin due to its different precession dynamics 
as the electron states change during their subsequent optical pumping 
\cite{PhysRevA.87.012301,zhang2025extendingmeasuringdephasingtimes}. 
Thus, the pumping laser depolarizes the nuclear spin \cite{chakraborty2017polarizing,PhysRevApplied.12.064047}.

\begin{figure}[t]
\begin{centering}
\includegraphics[width=1\linewidth]{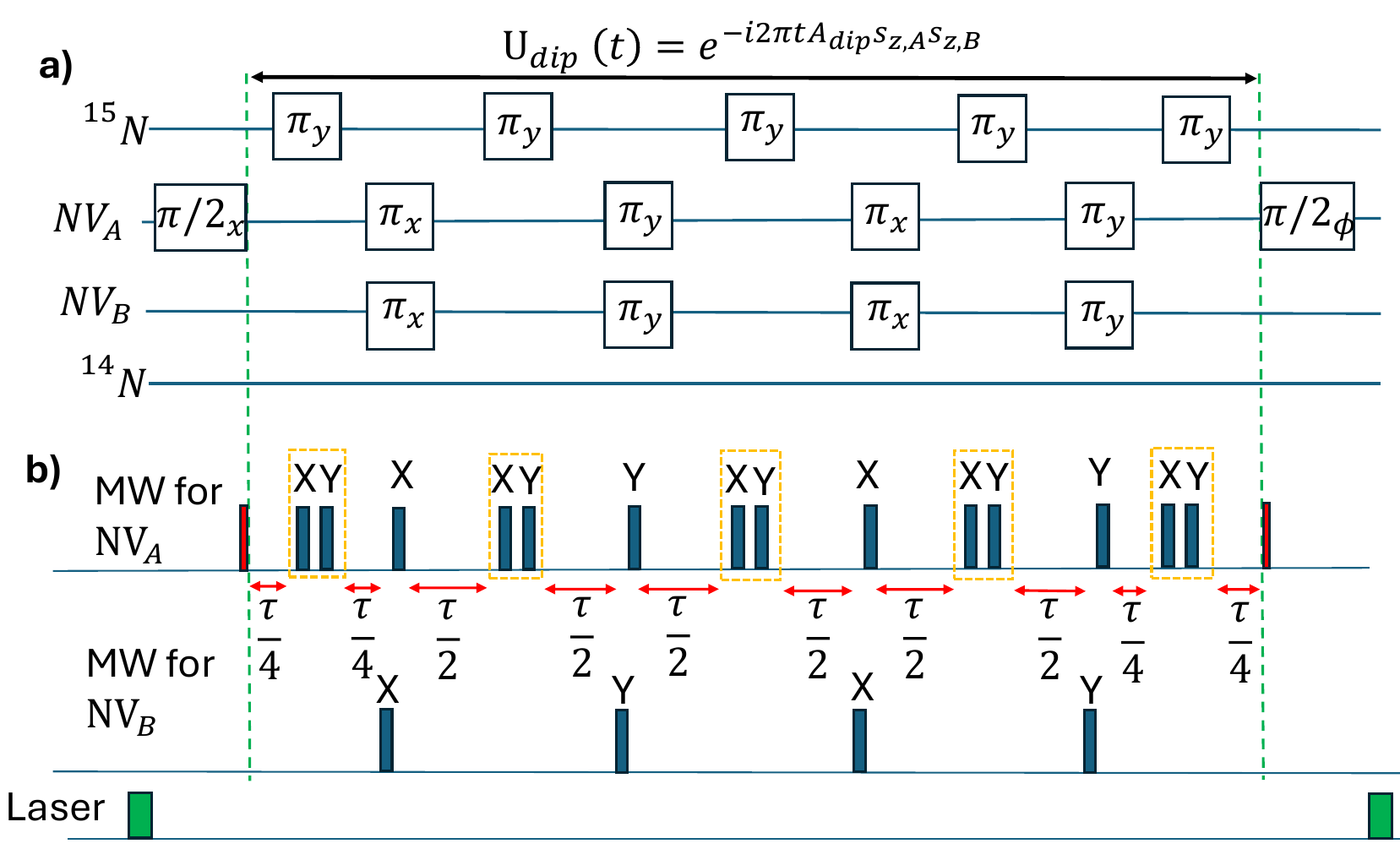}
\par\end{centering}
\centering{}\caption{ (a) Gate sequence for demonstrating the DCE $U_\text{dip}(t)$ (up to a $\pi_y$ for $^{15}\mathrm{N}$), implemented by inserting spin echos in the middle of the pulse spaces in the standard XY4 DD sequnece, where we assume instantaneous gate operations. The first $\pi/2$ pulse creates equal superposition of states $\ket{0}$ and $\ket{-1}$ in NV$_A$, which evolves under $U_\text{dip}(t)$.  
Then second $\pi/2$ pulse converts the coherence to population for detection. Here we choose the phase $\phi$ as $\pm x$ respectively and use the difference between the two measured signals to obtain the evolved coherence (see more details in the \textcolor{blue}{SM.V.F}).  
(b) Schematic of the pulse sequence. The red rectangles denote the $\pi/2$-rotations, the blue the $\pi_{x}$ and $\pi_{y}$-rotations. The Rabi frequency for MW pulses is 15 MHz $\gg A_{dip}$ (see \protect\cite{Supplemental} Table.\textcolor{blue}{SM.II}), which makes the microwave pulse durations short enough, so we can neglect their durations in implementing $U_\text{dip}(t)$.  
The sequence in the dashed box is designed by the optimal control to implement the operation $\pi_y$ for $^{15}\mathrm{N}$ (see details in the \textcolor{blue}{SM.III}). 
In optimizing the parameters, we make this sequence robust against dephasing of the electron spin. Moreover contrary to the single $\pi$-pulses on each NV the sequence in the dashed box applies only the operation to $^{15}\mathrm{N}$ by freezing the other evolutions. Therefore we do not include the  durations of the sequences in the dashed boxes for implementing  $U_\text{dip}(t)$, and we  can be approximately have $t=4\tau$.
}\label{coupling}
\end{figure}

{\it $^{15}\mathrm{N}$ refocused NV-NV dipolar coupled evolution (DCE).--}
To implement and demonstrate the DCE (up to $\pi-$ operations to $^{15}\mathrm{N}$ \cite{LINDEN199928})
\begin{equation}\label{dip_evol}
     U_{dip}(t) =e^{-i2\pi t A_{dip} s_{z,A}s_{z,B}}
\end{equation}
we use the gate sequence in Fig. \ref{coupling}(a) with $A_{dip}$ denoting the dipolar coupling strength between two NVs, in a space consisting of 3 qubits and 1 qutrit in the basis 
\begin{eqnarray}
&  & \{|1\rangle, |0\rangle, |-1\rangle\}_{^{14}\mathrm{N}}\otimes \{ |0\rangle, |-1\rangle\}_{NV_B}\otimes
     \nonumber \\  
 &  & \{ |0\rangle, |-1\rangle\}_{NV_A} \otimes\{ |\uparrow\rangle, |\downarrow\rangle\}_{^{15}\mathrm{N}}
\end{eqnarray}\label{basis4} 
by choosing suitable rotating frame \cite{10.1098/rspa.1998.0170,Dolde2014} (see SM \textcolor{blue}{SM.II.A}). 
The first $\pi/2$ pulse creates coherence in NV$_A$, which evolves under $U_{dip}$ for total evolution time $t$. Then second $\pi/2$ pulse converts the coherence to population for detection(see more details in the \textcolor{blue}{SM.V.F}).\\
To implement the $\pi_y$ to $^{15}\mathrm{N}$
we use the pulse sequence similar to Fig. \ref{figFID}(d), with further numerically optimizing the parameters (listed in Table \ref{EM:tab:opt_params2}), which makes the sequence robust against the frequency offset over a range of $0.4 ~\mathrm{MHz}$ to suppress the effects from the dipolar coupling between the two NVs (see \cite{Supplemental}, Fig. \textcolor{blue}{SM.2} and \textcolor{blue}{SM.3}).  
 Figure \ref{coupling}(b) shows the whole pulse sequence to implement Fig. \ref{coupling}(a). 

\begin{figure}[t]
\begin{centering}
\includegraphics[width=1\linewidth]{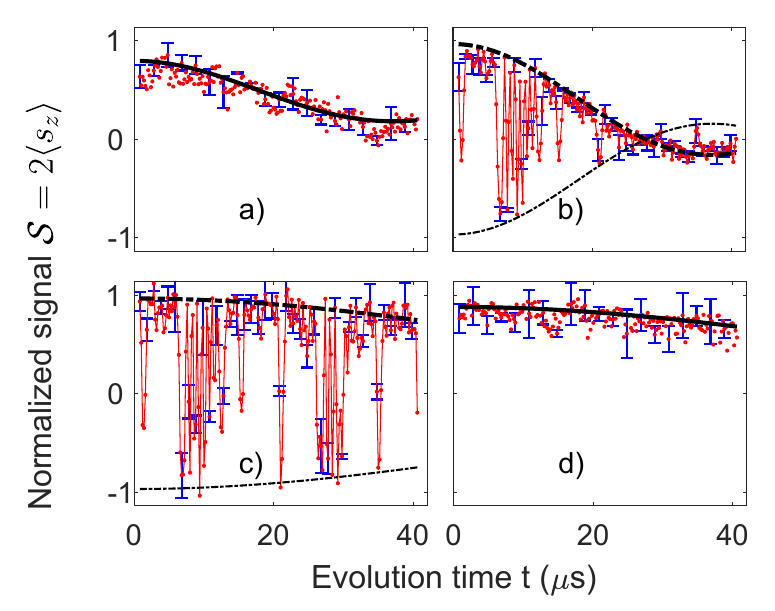}
\par\end{centering}
\centering{}\caption{(a) Normalized experimental signal vs. evolution time $t$, obtained  from the pulse sequence in Fig. \ref{coupling}(b), with more details  in SM \textcolor{blue}{SM.V.B} and \textcolor{blue}{SM.V.F}. The error bars show standard errors in the photon counting statistics.  (b-d) Experiment results by switching off certain $\pi$ operations in Fig. \ref{coupling} (a):  
(b) The $\pi$ operations to $^{15}\mathrm{N}$ are deactivated, (c) $\pi$  operations to NV$_B$ and $^{15}\mathrm{N}$ are deactivated, and (d)  the $\pi$  operations applied to NV$_B$ are deactivated.}\label{couplingRes}
\end{figure}

In Fig. \ref{couplingRes}(a), we show the experimental results obtained in NV-NV pair 2. The details on the normalization of the signals and the measured coherence are presented in \cite{Supplemental}, sections \textcolor{blue}{SM.V.B} and \textcolor{blue}{SM.V.F}.  
The experimental data in Fig. \ref{couplingRes}(a) can be fitted as 
%
\begin{equation}
    S^{exp}(t)= b + a r_B e^{-(t/T_2)^2} S^{th}(t)\label{eq:dip_coupl_fit}
\end{equation}
with $S^{th}(t)=\cos[2\pi (A_{dip}/2)t]$ and $t=4\tau$ (see Fig. \ref{coupling}). Here $T_2=80$ $\mu$s denotes the decoherence time of the electron spin in NV$_A$. The dipolar coupling strength $A_{dip}=25.7$ kHz is measured by the standard double electron-electron resonance (DEER) experiment \cite{Grotz_2011,PhysRevX.15.021069}, with the details shown in \cite{Supplemental}, sec. \textcolor{blue}{SM.V.D}.  
The factor $r_B=0.7$ denotes the rate of negatively charged state of NV$_B$\cite{aslam2013photo}, see more details in the \cite{Supplemental}, sec. \textcolor{blue}{SM.V.B}.  
The fit parameters $a=a_1$ and $b=b_1$, where $a$ describes the ratio between experiment and theory with ideal value of 1 and $b$ as the offset, are listed in Table \ref{tab:params_fit_exp}. Similar results were obtained for NV pair 1, see \cite{Supplemental}, Fig. \textcolor{blue}{SM.12}. 
 
 For comparison, we perform different scenarios by switching 
 off the $\pi$ operations on certain qubits, and show the results in Figs. \ref{couplingRes} (b-d). In Table \ref{tab:params_fit_exp}, we list the  survived interactions that are controlled by the choices of the $\pi$ operations. 
 In Fig. \ref{couplingRes} (b),  
 we use the same model to fit the envelope of the signals,  with different fit parameters $a=\pm a_2$ and $a=\pm b_2$ for the thick and thin dash-dotted curves. In Fig. \ref{couplingRes} (c), we fit the envelope using 
 \begin{equation}
     S^{exp}(t)=  (a/2) e^{-(t/T_2)^2}\label{fitexp3} 
\end{equation}
 with parameters $a=\pm a_3$, corresponding the thick and thin dash-dotted curves, respectively. In Fig. \ref{couplingRes} (d), we use the same fit model shown in Eq. \eqref{fitexp3}, by replacing $a_3$ by $a_4$. It is evident from Fig. \ref{couplingRes}(a) that our sequence with the $\pi_y$ rotations makes the interaction essentially insensitive to the evolution time and thus to the inter-pulse spacing. This is in contrast to standard DEER when only specific pulse spacings can be used to achieve the target dipolar interaction \cite{PhysRevX.15.021069}. 

Using the results in Table \ref{tab:params_fit_exp}, we can estimate the experimental fidelity of the echo ($\pi_y$) to $^{15}\mathrm{N}$ is $95\%$. The main error is attributed to the infidelity of the pulse sequence for $\pi_y$ on $^{15}\mathrm{N}$,  with details shown in \cite{Supplemental}, sec. \textcolor{blue}{SM.V.G} and \textcolor{blue}{SM.V.I}.   
By comparing the curves in Fig. \ref{couplingRes} (a-b) or (c-d), the vanishing dips in Figs. \ref{couplingRes} (a) and (d) verify the well decoupling of the hyperfine coupling from $^{15}\mathrm{N}$. Through calculating the ratio between the average error in Fig. \ref{couplingRes} (d) and maximal amplitude of the dips in Fig. \ref{couplingRes} (c), we estimate that the effect of the hyperfine interaction with $^{15}\mathrm{N}$ is suppressed by about $93\%$.

\begin{table}[b]
    \centering
    \begin{tabular}{|c|c|c|c|c|c|c|c|}
    \hline
       Exp. & $\pi$ to  & $\pi$ to & $\pi$ to &  Coupling  &  Coupling    &  $a_i$   & $b_k$     \\
       
        & $^{15}\mathrm{N}$ & NV$_A$ &  NV$_B$ & NV$_A$- $^{15}\mathrm{N}$& NV$_A$-NV$_B$  &     &   \\
        \hline   
       (a) &\checkmark & \checkmark & \checkmark & \xmark &  \checkmark  &  $0.48$ & $0.46$\\
        \hline  
      (b) &\xmark & \checkmark & \checkmark & \checkmark &  \checkmark  &  $0.89$ & $0.34$\\
        \hline    
    (c) & \xmark& \checkmark & \xmark & \checkmark &  \xmark  &  $0.97$ & -\\
            \hline      
    (d) &\checkmark & \checkmark & \xmark & \xmark &  \xmark  &  $0.88$ & -\\
            \hline      
    \end{tabular}
    \caption{The survived interactions and fit parameters for experiment results (a-d) in Fig. \ref{couplingRes}, where $a_i$ with $i$=1, ..., 4, corresponding to experiments (a-d), and  $b_k$ with $k$=1,2, to experiments (a-b).  The symbols check and cross denote switching on and off, respectively. }
    \label{tab:params_fit_exp}
\end{table}

{\it Conclusion.--}We proposed and implemented an efficient quantum control protocol on the intrinsic nuclear spins in NV-NV pairs. The fundamental operations, 
such as for polarization transfer and decoupling the nuclear spin, can be implemented by only two or three fast, rectangular MW pulses, which is much faster than traditional radio-frequency pulses. We also combined the protocol with dynamical decoupling to implement efficient and robust spin-refocused dipolar coupling evolution between the electron spins of two NV centers. Our results are an essential step towards improving NV-NV electron spin gate fidelities and scaling diamond quantum registers. They are also applicable in other hybrid systems, where polarizing the nuclear spins \cite{,PhysRevX.15.021069} and refocusing their interactions with other spins and in other defects is necessary \cite{PhysRevLett.134.043603}.      

{\it Acknowledgment.--}
We thank Matthias Mueller, Ressa S. Said, Philipp J. Vetter, Fabian Müller, Rene Wolters and Florian Ferlemann for helpful discussions. 
This work has been supported by the German Federal Ministry of Research, Technology and Space (BMFTR) via future cluster QSENS and projects EXTRASENS (13N16935), DIAQNOS (No. 13N16463), quNV2.0 (No. 13N16707,  Deutsche Forschungsgemeinschaft (DFG) via projects 386028944, 387073854, 445243414, 491245864, 499424854, 532771161, 546850640, and joint DFG/JST ASPIRE program via project 554644981, European Union’s HORIZON Europe program via projects   SPINUS (No. 101135699), CQuENS (No.101135359), QCIRCLE (No. 101059999) and FLORIN (No. 101086142), QUANTERA via Project MultiQS  and Mf-QDS European Research Council (ERC) via Synergy grant HyperQ (No. 856432), Fraunhofer competence center via KQCBW25, IQST and Carl-Zeiss-Stiftung.
\bibliography{references}

@misc{mueller2026quantumcontrol,
      title={Quantum Control}, 
      author={Matthias M. Müller and Tommaso Calarco and Felix Motzoi},
      year={2026},
      eprint={2611.16117},
      archivePrefix={arXiv},
      primaryClass={quant-ph},
      url={https://arxiv.org/abs/2611.16117}, 
}

@Article{Abobeih2022,
author={Abobeih, M. H.
and Wang, Y.
and Randall, J.
and Loenen, S. J. H.
and Bradley, C. E.
and Markham, M.
and Twitchen, D. J.
and Terhal, B. M.
and Taminiau, T. H.},
title={Fault-tolerant operation of a logical qubit in a diamond quantum processor},
journal={Nature},
year={2022},
month={Jun},
day={01},
volume={606},
number={7916},
pages={884-889},
issn={1476-4687},
doi={10.1038/s41586-022-04819-6},
url={https://doi.org/10.1038/s41586-022-04819-6}
}

@misc{vanriggelen2026highfidelitytwoqubitgates7qubit,
      title={High-fidelity two-qubit gates in a 7-qubit register for quantum networks}, 
      author={Margriet van Riggelen and Jiwon Yun and H. Benjamin van Ommen and Tim H. Taminiau},
      year={2026},
      eprint={2606.14847},
      archivePrefix={arXiv},
      primaryClass={quant-ph},
      url={https://arxiv.org/abs/2606.14847}, 
}

@article{Grotz_2011,
doi = {10.1088/1367-2630/13/5/055004},
url = {https://doi.org/10.1088/1367-2630/13/5/055004},
year = {2011},
month = {may},
publisher = {},
volume = {13},
number = {5},
pages = {055004},
author = {Grotz, Bernhard and Beck, Johannes and Neumann, Philipp and Naydenov, Boris and Reuter, Rolf and Reinhard, Friedemann and Jelezko, Fedor and Wrachtrup, JÃ¶rg and Schweinfurth, David and Sarkar, Biprajit and Hemmer, Philip},
title = {Sensing external spins with nitrogen-vacancy diamond},
journal = {New Journal of Physics}
}

@article{PhysRevLett.134.043603,
  title = {Coherent Control of a Long-Lived Nuclear Memory Spin in a Germanium-Vacancy Multi-Qubit Node},
  author = {Grimm, Nick and Senkalla, Katharina and Vetter, Philipp J. and Frey, Jurek and Gundlapalli, Prithvi and Calarco, Tommaso and Genov, Genko and M{\"u}ller, Matthias M. and Jelezko, Fedor},
  journal = {Phys. Rev. Lett.},
  volume = {134},
  issue = {4},
  pages = {043603},
  numpages = {8},
  year = {2025},
  month = {Jan},
  publisher = {American Physical Society},
  doi = {10.1103/PhysRevLett.134.043603},
  url = {https://link.aps.org/doi/10.1103/PhysRevLett.134.043603}
}

@article{PhysRevLett.115.110502,
	Author = {Zhang, Jingfu and Suter, Dieter},
	Issue = {11},
	Journal = {Phys. Rev. Lett.},
	Month = {Sep},
	Numpages = {5},
	Pages = {110502},
	Publisher = {American Physical Society},
	Title = {Experimental Protection of Two-Qubit Quantum Gates against Environmental Noise by Dynamical Decoupling},
	Volume = {115},
	Year = {2015}}

@article{Howard_2006,
doi = {10.1088/1367-2630/8/3/033},
url = {https://dx.doi.org/10.1088/1367-2630/8/3/033},
year = {2006},
month = {mar},
publisher = {},
volume = {8},
number = {3},
pages = {33},
author = {Howard, M and Twamley, J and Wittmann, C and Gaebel, T and Jelezko, F and Wrachtrup, J},
title = {Quantum process tomography and Linblad estimation of a solid-state qubit},
journal = {New Journal of Physics}
}

@article{LINDEN199928,
title = {Pulse sequences for NMR quantum computers: how to manipulate nuclear spins while freezing the motion of coupled neighbours},
journal = {Chemical Physics Letters},
volume = {305},
number = {1},
pages = {28-34},
year = {1999},
issn = {0009-2614},
doi = {https://doi.org/10.1016/S0009-2614(99)00339-5},
url = {https://www.sciencedirect.com/science/article/pii/S0009261499003395},
author = {Noah Linden and Barjat HervÃ© and Rodrigo J. Carbajo and Ray Freeman}
}

@article{RevModPhys.88.041001,
  title = {Colloquium: Protecting quantum information against environmental noise},
  author = {Suter, Dieter and \'Alvarez, Gonzalo A.},
  journal = {Rev. Mod. Phys.},
  volume = {88},
  issue = {4},
  pages = {041001},
  numpages = {23},
  year = {2016},
  month = {Oct},
  publisher = {American Physical Society},
  doi = {10.1103/RevModPhys.88.041001},
  url = {https://link.aps.org/doi/10.1103/RevModPhys.88.041001}
}

@article{
doi:10.1126/science.1220513,
author = {P. C. Maurer  and G. Kucsko  and C. Latta  and L. Jiang  and N. Y. Yao  and S. D. Bennett  and F. Pastawski  and D. Hunger  and N. Chisholm  and M. Markham  and D. J. Twitchen  and J. I. Cirac  and M. D. Lukin },
title = {Room-Temperature Quantum Bit Memory Exceeding One Second},
journal = {Science},
volume = {336},
number = {6086},
pages = {1283-1286},
year = {2012},
doi = {10.1126/science.1220513},
URL = {https://www.science.org/doi/abs/10.1126/science.1220513},
eprint = {https://www.science.org/doi/pdf/10.1126/science.1220513}}

@Article{Neumann2010,
author={Neumann, P.
and Kolesov, R.
and Naydenov, B.
and Beck, J.
and Rempp, F.
and Steiner, M.
and Jacques, V.
and Balasubramanian, G.
and Markham, M. L.
and Twitchen, D. J.
and Pezzagna, S.
and Meijer, J.
and Twamley, J.
and Jelezko, F.
and Wrachtrup, J.},
title={Quantum register based on coupled electron spins in a room-temperature solid},
journal={Nature Physics},
year={2010},
month={Apr},
day={01},
volume={6},
number={4},
pages={249-253},
issn={1745-2481},
doi={10.1038/nphys1536},
url={https://doi.org/10.1038/nphys1536}
}

@article{RevModPhys.76.1037,
  title = {NMR techniques for quantum control and computation},
  author = {Vandersypen, L. M. K. and Chuang, I. L.},
  journal = {Rev. Mod. Phys.},
  volume = {76},
  issue = {4},
  pages = {1037--1069},
  numpages = {0},
  year = {2005},
  month = {Jan},
  publisher = {American Physical Society},
  doi = {10.1103/RevModPhys.76.1037},
  url = {https://link.aps.org/doi/10.1103/RevModPhys.76.1037}
}

@article{PhysRevA.87.012301,
  title = {Room-temperature high-speed nuclear-spin quantum memory in diamond},
  author = {Shim, J. H. and Niemeyer, I. and Zhang, J. and Suter, D.},
  journal = {Phys. Rev. A},
  volume = {87},
  issue = {1},
  pages = {012301},
  numpages = {6},
  year = {2013},
  month = {Jan},
  publisher = {American Physical Society},
  doi = {10.1103/PhysRevA.87.012301},
  url = {https://link.aps.org/doi/10.1103/PhysRevA.87.012301}
}

@article{zhang2025extendingmeasuringdephasingtimes,
  title = {Extending and measuring dephasing times of nuclear spins in NV centers of diamond},
  author = {Zhang, Jingfu and Hegde, Swathi S. and Jelezko, Fedor and Suter, Dieter},
  journal = {Phys. Rev. B},
  volume = {114},
  issue = {14},
  pages = {144411},
  numpages = {7},
  year = {2026},
  month = {Sep},
  publisher = {American Physical Society},
  doi = {10.1103/c1ng-bsnr},
  url = {https://link.aps.org/doi/10.1103/c1ng-bsnr}
}

@article{PhysRevA.78.010303,
  title = {Universal control of nuclear spins via anisotropic hyperfine interactions},
  author = {Hodges, J. S. and Yang, J. C. and Ramanathan, C. and Cory, D. G.},
  journal = {Phys. Rev. A},
  volume = {78},
  issue = {1},
  pages = {010303(R)},
  numpages = {4},
  year = {2008},
  month = {Jul},
  publisher = {American Physical Society},
  doi = {10.1103/PhysRevA.78.010303},
  url = {https://link.aps.org/doi/10.1103/PhysRevA.78.010303}
}

@article{PhysRevX.9.031045,
  title = {A Ten-Qubit Solid-State Spin Register with Quantum Memory up to One Minute},
  author = {Bradley, C. E. and Randall, J. and Abobeih, M. H. and Berrevoets, R. C. and Degen, M. J. and Bakker, M. A. and Markham, M. and Twitchen, D. J. and Taminiau, T. H.},
  journal = {Phys. Rev. X},
  volume = {9},
  issue = {3},
  pages = {031045},
  numpages = {12},
  year = {2019},
  month = {Sep},
  publisher = {American Physical Society},
  doi = {10.1103/PhysRevX.9.031045},
  url = {https://link.aps.org/doi/10.1103/PhysRevX.9.031045}
}

@Article{Taminiau2014,
author={Taminiau, T. H.
and Cramer, J.
and van der Sar, T.
and Dobrovitski, V. V.
and Hanson, R.},
title={Universal control and error correction in multi-qubit spin registers in diamond},
journal={Nature Nanotechnology},
year={2014},
month={Mar},
day={01},
volume={9},
number={3},
pages={171-176},
issn={1748-3395},
doi={10.1038/nnano.2014.2},
url={https://doi.org/10.1038/nnano.2014.2}
}

@article{PhysRevA.101.032347,
  title = {Limited-control metrology approaching the Heisenberg limit without entanglement preparation},
  author = {Tratzmiller, Benedikt and Chen, Qiong and Schwartz, Ilai and Huelga, Susana F. and Plenio, Martin B.},
  journal = {Phys. Rev. A},
  volume = {101},
  issue = {3},
  pages = {032347},
  numpages = {11},
  year = {2020},
  month = {Mar},
  publisher = {American Physical Society},
  doi = {10.1103/PhysRevA.101.032347},
  url = {https://link.aps.org/doi/10.1103/PhysRevA.101.032347}
}

@article{Lantano2025unlockingheisenberg,
  doi = {10.22331/q-2025-01-14-1590},
  url = {https://doi.org/10.22331/q-2025-01-14-1590},
  title = {Unlocking {H}eisenberg {S}ensitivity with {S}equential {W}eak {M}easurement {P}reparation},
  author = {Lanta{\~{n}}o, T. B. and Yang, Dayou and Audenaert, K. M. R. and Huelga, S. F. and Plenio, M. B.},
  journal = {{Quantum}},
  issn = {2521-327X},
  publisher = {{Verein zur F{\"{o}}rderung des Open Access Publizierens in den Quantenwissenschaften}},
  volume = {9},
  pages = {1590},
  month = jan,
  year = {2025}
}

@article{PhysRevA.76.032326,
  title = {Switched control of electron nuclear spin systems},
  author = {Khaneja, Navin},
  journal = {Phys. Rev. A},
  volume = {76},
  issue = {3},
  pages = {032326},
  numpages = {8},
  year = {2007},
  month = {Sep},
  publisher = {American Physical Society},
  doi = {10.1103/PhysRevA.76.032326},
  url = {https://link.aps.org/doi/10.1103/PhysRevA.76.032326}
}

@Article{Dolde2014,
author={Dolde, Florian
and Bergholm, Ville
and Wang, Ya
and Jakobi, Ingmar
and Naydenov, Boris
and Pezzagna, S{\~A}{\textcopyright}bastien
and Meijer, Jan
and Jelezko, Fedor
and Neumann, Philipp
and Schulte-Herbr{\~A}{\textonequarter}ggen, Thomas
and Biamonte, Jacob
and Wrachtrup, J{\~A}{\textparagraph}rg},
title={High-fidelity spin entanglement using optimal control},
journal={Nature Communications},
year={2014},
month={Feb},
day={28},
volume={5},
number={1},
pages={3371},
issn={2041-1723},
doi={10.1038/ncomms4371},
url={https://doi.org/10.1038/ncomms4371}
}

@article{10.1098/rspa.1998.0170,
    author = {Chuang, I. L. and Gershenfeld, N.  and Kubinec, M. G.  and Leung, D. W.},
    title = {Bulk quantum computation with nuclear magnetic resonance: theory and experiment},
    journal = {Proceedings of the Royal Society A: Mathematical, Physical and Engineering Sciences},
    volume = {454},
    number = {1969},
    pages = {447-467},
    year = {1998},
    month = {01},
    issn = {1364-5021},
    doi = {10.1098/rspa.1998.0170},
    url = {https://doi.org/10.1098/rspa.1998.0170},
    eprint = {https://royalsocietypublishing.org/rspa/article-pdf/454/1969/447/633952/rspa.1998.0170.pdf},
}

@book{Mitchell:1998:IGA:522098,
 author = {Mitchell, Melanie},
 title = {An  Introduction to Genetic Algorithms},
 year = {1998},
 isbn = {0262631857},
 publisher = {MIT Press},
 address = {Cambridge, MA, USA},
}

@article{Suter201750,
	Author = {Dieter Suter and Fedor Jelezko},
	Issn = {0079-6565},
	Journal = {Progress in Nuclear Magnetic Resonance Spectroscopy},
	Pages = {50 - 62},
	Title = {Single-spin magnetic resonance in the nitrogen-vacancy center of diamond},
	Volume = {98-99},
	Year = {2017},
    doi={10.1016/j.pnmrs.2016.12.001}}

@Article{Rovny2025,
author={Rovny, Jared
and Kolkowitz, Shimon
and de Leon, Nathalie P.},
title={Multi-qubit nanoscale sensing with entanglement as a resource},
journal={Nature},
year={2025},
month={Nov},
day={01},
volume={647},
number={8091},
pages={876-882},
issn={1476-4687},
doi={10.1038/s41586-025-09760-y},
url={https://doi.org/10.1038/s41586-025-09760-y}
}

@Article{Zhou2025,
author={Zhou, Xu
and Wang, Mengqi
and Ye, Xiangyu
and Sun, Haoyu
and Guo, Yuhang
and Han, Shuo
and Chai, Zihua
and Ji, Wentao
and Xia, Kangwei
and Shi, Fazhan
and Wang, Ya
and Du, Jiangfeng},
title={Entanglement-enhanced nanoscale single-spin sensing},
journal={Nature},
year={2025},
month={Nov},
day={01},
volume={647},
number={8091},
pages={883-888},
issn={1476-4687},
doi={10.1038/s41586-025-09790-6},
url={https://doi.org/10.1038/s41586-025-09790-6}
}

@book{nielsen,
	Address = {Cambridge},
	Author = {M. A. Nielsen and I. L. Chuang},
	Publisher = {Cambridge University Press},
	Title = {Quantum Computation and Quantum Information},
	Year = {2000}}

@article{RevModPhys.89.035002,
  title = {Quantum sensing},
  author = {Degen, C. L. and Reinhard, F. and Cappellaro, P.},
  journal = {Rev. Mod. Phys.},
  volume = {89},
  issue = {3},
  pages = {035002},
  numpages = {39},
  year = {2017},
  month = {Jul},
  publisher = {American Physical Society},
  doi = {10.1103/RevModPhys.89.035002},
  url = {https://link.aps.org/doi/10.1103/RevModPhys.89.035002}
}

@article{hegde2020efficient,
  title={Efficient quantum gates for individual nuclear spin qubits by indirect control},
  author={Hegde, Swathi S and Zhang, Jingfu and Suter, Dieter},
  journal={Physical review letters},
  volume={124},
  number={22},
  pages={220501},
  year={2020},
  doi={10.1103/PhysRevLett.124.220501},
  publisher={APS}
}

@article{PhysRevApplied.12.064047,
  title = {Improved Indirect Control of Nuclear Spins in Diamond N-V Centers},
  author = {Zhang, Jingfu and Hegde, Swathi S. and Suter, Dieter},
  journal = {Phys. Rev. Appl.},
  volume = {12},
  issue = {6},
  pages = {064047},
  numpages = {11},
  year = {2019},
  month = {Dec},
  publisher = {American Physical Society},
  doi = {10.1103/PhysRevApplied.12.064047},
  url = {https://link.aps.org/doi/10.1103/PhysRevApplied.12.064047}
}

@article{Chen_2013,
doi = {10.1209/0295-5075/101/67003},
url = {https://dx.doi.org/10.1209/0295-5075/101/67003},
year = {2013},
month = {mar},
publisher = {EDP Sciences, IOP Publishing and SocietÃ  Italiana di Fisica},
volume = {101},
number = {6},
pages = {67003},
author = {Chen, X.-D. and Sun, F.-W. and Zou, C.-L. and Cui, J.-M. and Zhou, L.-M. and Guo, G.-C.},
title = {Vector magnetic field sensing by a single nitrogen vacancy center in diamond},
journal = {Europhysics Letters}
}

@article{PhysRevX.15.021069,
  title = {High-Fidelity Electron Spin Gates for Scaling Diamond Quantum Registers},
  author = {Joas, T. and Ferlemann, F. and Sailer, R. and Vetter, P. J. and Zhang, J. and Said, R. S. and Teraji, T. and Onoda, S. and Calarco, T. and Genov, G. and M\"uller, M. M. and Jelezko, F.},
  journal = {Phys. Rev. X},
  volume = {15},
  issue = {2},
  pages = {021069},
  numpages = {29},
  year = {2025},
  month = {May},
  publisher = {American Physical Society},
  doi = {10.1103/PhysRevX.15.021069},
  url = {https://link.aps.org/doi/10.1103/PhysRevX.15.021069}
}

@article{balasubramanian2008nanoscale,
  title={Nanoscale imaging magnetometry with diamond spins under ambient conditions},
  author={Balasubramanian, Gopalakrishnan and Chan, IY and Kolesov, Roman and Al-Hmoud, Mohannad and Tisler, Julia and Shin, Chang and Kim, Changdong and Wojcik, Aleksander and Hemmer, Philip R and Krueger, Anke and others},
  journal={Nature},
  volume={455},
  number={7213},
  pages={648--651},
  year={2008},
  doi = {10.1038/nature07278},
  publisher={Nature Publishing Group UK London}
}

@article{BINDER201785,
title = {Qudi: A modular python suite for experiment control and data processing},
journal = {SoftwareX},
volume = {6},
pages = {85-90},
year = {2017},
issn = {2352-7110},
doi = {https://doi.org/10.1016/j.softx.2017.02.001},
url = {https://www.sciencedirect.com/science/article/pii/S2352711017300055},
author = {Jan M. Binder and Alexander Stark and Nikolas Tomek and Jochen Scheuer and Florian Frank and Kay D. Jahnke and Christoph Müller and Simon Schmitt and Mathias H. Metsch and Thomas Unden and Tobias Gehring and Alexander Huck and Ulrik L. Andersen and Lachlan J. Rogers and Fedor Jelezko}
}

@misc{shim2013characterizationhyperfineinteractionsingle,
      title={Characterization of hyperfine interaction between single electron and single nuclear spins in diamond assisted by quantum beat from the nuclear spin}, 
      author={J. H. Shim and B. Nowak and I. Niemeyer and J. Zhang and F. D. Brandao and D. Suter},
      year={2013},
      eprint={1307.0257},
      archivePrefix={arXiv},
      primaryClass={quant-ph},
      url={https://arxiv.org/abs/1307.0257}, 
}

@Article{Buergler2023,
author={Bürgler, B.
and Sjolander, T. F.
and Brinza, O.
and Tallaire, A.
and Achard, J.
and Maletinsky, P.},
title={All-optical nuclear quantum sensing using nitrogen-vacancy centers in diamond},
journal={npj Quantum Information},
year={2023},
month={Jun},
day={10},
volume={9},
number={1},
pages={56},
issn={2056-6387},
doi={10.1038/s41534-023-00724-6},
url={https://doi.org/10.1038/s41534-023-00724-6}
}

@article{PhysRevB.94.060101,
  title = {Characterization of hyperfine interaction between an NV electron spin and a first-shell $^{13}\mathrm{C}$ nuclear spin in diamond},
  author = {Rao, K. Rama Koteswara and Suter, Dieter},
  journal = {Phys. Rev. B},
  volume = {94},
  issue = {6},
  pages = {060101},
  numpages = {5},
  year = {2016},
  month = {Aug},
  publisher = {American Physical Society},
  doi = {10.1103/PhysRevB.94.060101},
  url = {https://link.aps.org/doi/10.1103/PhysRevB.94.060101}
}

@article{li1995importance,
  title={The importance of XY-8 phase cycling in the rotational-echo double-resonance experiment with total sideband suppression},
  author={Li, Yan and Evans, Jeremy NS},
  journal={Journal of Magnetic Resonance, Series A},
  volume={116},
  number={2},
  pages={150--155},
  year={1995},
  publisher={Elsevier}
}

@article{jacques2009dynamic,
  title={Dynamic Polarization of Single Nuclear Spins by Optical Pumping of Nitrogen-Vacancy<? format?> Color Centers in Diamond at Room Temperature},
  author={Jacques, V and Neumann, P and Beck, J and Markham, M and Twitchen, D and Meijer, J and Kaiser, F and Balasubramanian, G and Jelezko, F and Wrachtrup, J},
  journal={Physical review letters},
  volume={102},
  number={5},
  pages={057403},
  year={2009},
  publisher={APS}
}

@article{chakraborty2017polarizing,
  title={Polarizing the electronic and nuclear spin of the NV-center in diamond in arbitrary magnetic fields: analysis of the optical pumping process},
  author={Chakraborty, Tanmoy and Zhang, Jingfu and Suter, Dieter},
  journal={New Journal of Physics},
  volume={19},
  number={7},
  pages={073030},
  year={2017},
  doi={10.1088/1367-2630/aa7727},
  publisher={IOP Publishing}
}

@article{haruyama2019triple,
  title={Triple nitrogen-vacancy centre fabrication by C5N4H n ion implantation},
  author={Haruyama, Moriyoshi and Onoda, Shinobu and Higuchi, Taisei and Kada, Wataru and Chiba, Atsuya and Hirano, Yoshimi and Teraji, Tokuyuki and Igarashi, Ryuji and Kawai, Sora and Kawarada, Hiroshi and others},
  journal={Nature communications},
  volume={10},
  number={1},
  pages={2664},
  year={2019},
  doi={10.1038/s41467-019-10529-x},
  publisher={Nature Publishing Group UK London}
}

@article{souza2012robust,
  title={Robust dynamical decoupling},
  author={Souza, Alexandre M and {\'A}lvarez, Gonzalo A and Suter, Dieter},
  journal={Philosophical Transactions of the Royal Society A: Mathematical, Physical and Engineering Sciences},
  volume={370},
  number={1976},
  pages={4748--4769},
  year={2012},
  doi={10.1098/rsta.2011.0355},
  publisher={The Royal Society}
}

@article{arute2019quantum,
  title={Quantum supremacy using a programmable superconducting processor},
  author={Arute, Frank and Arya, Kunal and Babbush, Ryan and Bacon, Dave and Bardin, Joseph C and Barends, Rami and Biswas, Rupak and Boixo, Sergio and Brandao, Fernando GSL and Buell, David A and others},
  journal={nature},
  volume={574},
  number={7779},
  pages={505--510},
  year={2019},
  doi={10.1038/s41586-019-1666-5},
  publisher={Nature Publishing Group UK London}
}

@article{spohn2025quantum,
  title={Quantum Memory Enhanced Multipoint Correlation Spectroscopy for Statistically Polarized NMR},
  author={Spohn, Tobias and Staudenmaier, Nicolas and Vetter, Philipp J and Joas, Timo and Unden, Thomas and Schwartz, Ilai and Neumann, Philipp and Genov, Genko and Jelezko, Fedor},
  journal={Physical Review Letters},
  volume={135},
  number={25},
  pages={250801},
  year={2025},
  doi={10.1103/1cj2-rxkm},
  publisher={APS}
}

@article{unden2016quantum,
  title={Quantum metrology enhanced by repetitive quantum error correction},
  author={Unden, Thomas and Balasubramanian, Priya and Louzon, Daniel and Vinkler, Yuval and Plenio, Martin B and Markham, Matthew and Twitchen, Daniel and Stacey, Alastair and Lovchinsky, Igor and Sushkov, Alexander O and others},
  journal={Physical review letters},
  volume={116},
  number={23},
  pages={230502},
  year={2016},
  doi = {10.1103/PhysRevLett.116.230502},
  publisher={APS}
}

@article{doherty2013nitrogen,
  title={The nitrogen-vacancy colour centre in diamond},
  author={Doherty, Marcus W and Manson, Neil B and Delaney, Paul and Jelezko, Fedor and Wrachtrup, J{\"o}rg and Hollenberg, Lloyd CL},
  journal={Physics Reports},
  volume={528},
  number={1},
  pages={1--45},
  year={2013},
  doi={https://doi.org/10.1016/j.physrep.2013.02.001},
  publisher={Elsevier}
}

@article{aslam2013photo,
  title={Photo-induced ionization dynamics of the nitrogen vacancy defect in diamond investigated by single-shot charge state detection},
  author={Aslam, Nabeel and Waldherr, Gerhald and Neumann, Philipp and Jelezko, Fedor and Wrachtrup, Joerg},
  journal={New Journal of Physics},
  volume={15},
  number={1},
  pages={013064},
  year={2013},
  doi={10.1088/1367-2630/15/1/013064},
  publisher={IOP Publishing}
}

@article{kimble2008quantum,
  title={The quantum internet},
  author={Kimble, H Jeff},
  journal={Nature},
  volume={453},
  number={7198},
  pages={1023--1030},
  year={2008},
  publisher={Nature Publishing Group UK London}
}

@misc{Supplemental,
title = {Supplemental Material at link, which includes Refs. [...] and more details on the theory, numerical optimizations, simulations, as well as additional experimental results.}
}

@article{reyes2025quantum,
  title={Quantum teleportation of a photon via absorption and emission for quantum repeater nodes},
  author={Reyes, Raustin and Sekiguchi, Yuhei and Ito, Daisuke and Fujiwara, Taichi and Watanabe, Kansei and Makino, Toshiharu and Kato, Hiromitsu and Kosaka, Hideo},
  journal={npj Quantum Information},
  volume={12},
  number={1},
  pages={25},
  year={2025},
  publisher={Nature Publishing Group UK, London}
}

@inproceedings{kumar2026instruction,
  title={Instruction-set architecture for programmable nv-center quantum repeater nodes},
  author={Kumar, Vinay and Cicconetti, Claudio and Bassoli, Riccardo and Conti, Marco and Passarella, Andrea},
  booktitle={2026 International Conference on Quantum Communications, Networking, and Computing (QCNC)},
  pages={1038--1044},
  year={2026},
  organization={IEEE}
}

@article{childress2006fault,
  title={Fault-tolerant quantum communication based on solid-state photon emitters},
  author={Childress, Lilian and Taylor, JM and S{\o}rensen, Anders S{\o}ndberg and Lukin, MD},
  journal={Physical review letters},
  volume={96},
  number={7},
  pages={070504},
  year={2006},
  publisher={APS}
}

@article{pezzagna2021quantum,
  title={Quantum computer based on color centers in diamond},
  author={Pezzagna, S{\'e}bastien and Meijer, Jan},
  journal={Applied Physics Reviews},
  volume={8},
  number={1},
  year={2021},
  publisher={AIP Publishing}
}

@article{PhysRevLett.117.130502,
  title = {Noise-Resilient Quantum Computing with a Nitrogen-Vacancy Center and Nuclear Spins},
  author = {Casanova, J. and Wang, Z.-Y. and Plenio, M. B.},
  journal = {Phys. Rev. Lett.},
  volume = {117},
  issue = {13},
  pages = {130502},
  numpages = {6},
  year = {2016},
  month = {Sep},
  publisher = {American Physical Society},
  doi = {10.1103/PhysRevLett.117.130502},
  url = {https://link.aps.org/doi/10.1103/PhysRevLett.117.130502}
}

\clearpage 
\onecolumngrid
\vspace{12pt}
\noindent\hrulefill \hspace{16pt} \textbf{End Matter} \hspace{16pt} \hrulefill
\vspace{12pt}
\twocolumngrid

\appendix
{\it Samples and experimental setup.--}\label{EM:Exp_setup}
The sample is fabricated from a type IIa electronic grade substrate from Element Six with a grown  $^{12}\mathrm{C}$ layer of $50 ~\mathrm{nm}$ thickness. The overgrown layer itself is isotopically purified $^{12}C$ ($99,999 ~\%$), which is done by a homemade plasma-enhanced chemical vapor deposition (CVD) reactor.
$\mathrm{N}^{14}-\mathrm{N}^{15}$-molecules are then implanted into the sample with implantation energy of 10 $\mathrm{keV}$ and implantation dose of $5\times 10^7/{\mathrm{cm^2}}$ \cite{haruyama2019triple,PhysRevX.15.021069}. This can be useful for the individually adressing by using the different hyperfine couplings of $^{14}\mathrm{N}$ and $^{15}\mathrm{N}$ pairs.
For the realization of the experiments we use a home-built confocal microscope setup, where a laser of $532 ~\mathrm{nm}$ wavelength from Laser Quantum GEM532 laser system is used. The air-immersion objective lens has a numerical aperture of 0.9. The microwave (MW) pulses are generated by an arbitrary wave generator (AWG, Tektronix AWG-70002A) and amplified by an amplifier of the company AR Germany (Amplifier Model No.
60S1G4AM3 with a frequency bandwidth of
0.7-4.2 GHz and a gain power of 60 W). The control fields are coupled to the sample by a copper wire of $20 ~\mu$m diameter.  The sequences are all generated by the software QUDI \cite{BINDER201785}.

{\it Optimal Control of $^{15}\mathrm{N}$ spin.--}\label{EM:Opt_contr_15N}
For a creation of certain nuclear gate,  such as  $U_p$, $U_c$, $U_c^{-1}$, or $\pi_y$ to $^{15}\mathrm{N}$, we use a pulse sequence consisting of $N_p$ rectangle MW pulses with fixed Rabi frequency
$\nu_{R}$, as illustrated in Fig. \ref{Pul}(a). 
The propagator
of a single MW pulse $k$ can be written as $U_{k}^{MW}=e^{-i\mathcal{H}_{k}^{MW}t_{k}}$
where 
\begin{equation}
\mathcal{H}_{k}^{MW}=\mathcal{H}_{s}+2\pi\nu_{R}[s_{x}\cos(\phi_{k})+s_{y}\sin(\phi_{k})] \label{Hamcontrol}
\end{equation}
and for free evolution $j$ as 
\begin{equation}
 U_{j}^{d}=e^{-i\mathcal{H}_{s}\tau_{j}}.\label{Hamfree}
\end{equation}
Here $s_{x,y}$
denote the pseudo-spin 1/2 operators for electron spin in NV$_{A}$,   $k=\{1,\cdots,N_p\}$ and $j=\{0,\cdots,N_p\}$ \cite{hegde2020efficient}.  $\mathcal{H}_{s}$ denotes $H_{NV_A,^{15}\mathrm{N}}$ for the 2 qubits system, or $H$ in Eq. (\textcolor{blue}{7}) of \cite{Supplemental} for the 3 qubits and 1 qutrit system.  The total unitary $U$ is a time order
product of the $U_{k}^{MW}$ and $U_{j}^{d}$, and is a function of
the pulse parameters $(t_{1},\cdots,t_{N_p},\phi_{1},\cdots,\phi_{N_p},\tau_{1},\cdots,\tau_{N_p})$.
The goal is to design $U$ with suitable pulse parameters such that
the gate fidelity $F_{g}=|\mathrm{Tr(U_{T}^{\dagger}U)}|/d$ is
maximized, where $d$ denotes the dimension of the corresponding subspace and  $U_{T}$ the target propagator. We used a genetic algorithm  as a numerical search method to obtain the best pulse parameters \cite{Mitchell:1998:IGA:522098,PhysRevApplied.12.064047}. 

For the applications with the known initial states, such as polarizing nuclear spin with the sequence $U_p$, we do not have to find a specific unitary propagator,
but it is sufficient to transfer the initial state $\rho_{ini}$
to a target state $\rho_{T}$. The actual final state is then $\rho=U\rho_{ini}U^{\dagger}$,
with  $\rho$ as a function of $(t_{1},\cdots,t_{N_p},\phi_{1},\cdots,\phi_{N_p},\tau_{1},\cdots,\tau_{N_p})$. 
We maximize the state fidelity $F_{s}=\mathrm{Tr}(\rho_{T}\rho)/\sqrt{\mathrm{Tr}(\rho_{T}^{2})\mathrm{Tr}(\rho^{2})}$. 

In optimizing the parameters, we can make the pulse sequence robust against the
fluctuations of the MW pulse amplitude (or Rabi frequency) and the static magnetic field that causes the offset of the electron transition offset \cite{hegde2020efficient,mueller2026quantumcontrol}. More details on the performance of the sequences can be found in \cite{Supplemental}, Figs. \textcolor{blue}{SM.2} and \textcolor{blue}{SM.3}. 
In Tables \ref{EM:tab:opt_params} and \ref{EM:tab:opt_params2}, we list the parameters for the operations shown in the first row. \\

\begin{table}[t!]
    \centering
    \begin{tabular}{|c|c|c|c|c|}
    \hline
        &$U_c$& $U_c^{-1}$ &  $U_{p}$ &$\pi_y$  \\
        \hline
        Fidelity & $F_s=0.97^*$ & $F_s=0.98^*$   & $F_s=0.99$ &$F_g=0.98$ \\
        \hline
        Rabi Frequency & $8.0$ & $8.0$    & $8.0$ &$15.0$ \\
        (MHz) &   &      &   & \\
        \hline
        $t_1$ (ns) & 39.8 &22.2    & 37.8 & 32.9 \\
        \hline
        $t_2$ (ns) & 67.0 & 42.8   & 59.2 & 33.2 \\
        \hline
        $t_3$ (ns) & 90.9   & 31.9 & 29.9 & 0 \\
    \hline
    $\phi_1$ ($^{\circ} $)  &  190.9  & 175.1      &205.2 & 0.0\\
    \hline
$\phi_2$ ($^{\circ} $) & 185.1   & 358.2     &192.0 & 90.0\\
    \hline
$\phi_3$ ($^{\circ} $) &  90.0   & 90.0     & 90.0 &-\\
    \hline
$\tau_0$ (ns)  &  0  & 0   &0 & 76.2\\
    \hline    
$\tau_1$ (ns) &  447.4   & 722.0      & 439.9& 802.9\\
    \hline
$\tau_2$ (ns) &  517.7   & 405.7    &458.4 & 910.9\\
    \hline    
$\tau_3$ (ns) & 439.0 & 494.1   &158.8 & 0\\
    \hline        
    \end{tabular}
    \caption{Parameters in for the unitary operations in NV-NV pair 1. (*Obtained from the parameters that are estimated in the ESR Ramsey experiment.)}
    \label{EM:tab:opt_params}
\end{table}

\begin{figure}[t]
\begin{centering}
\includegraphics[width=0.7\linewidth]{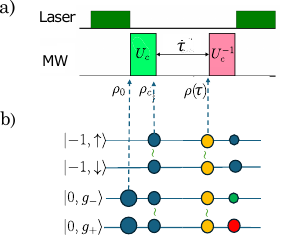} 
\par\end{centering}
\caption{Pulse sequence (a) and energy diagram (b) for measuring the FID of $^{15}$N.  
In figure (a), after the initialization of the electron spin with a $3 ~\mu s$ laser pulse, the operation $U_c$ creates the coherence (denoted by the vertical tilde) of the nuclear spin states in electron states $m_S=0$ and $m_S=-1$, respectively. After the free evolution  for time $\tau$, $U_c^{-1}$ converts the evolved coherence of the nuclear spin into the electron population, which can be detected by a second laser pulse.  
}\label{EM:figdiag}
\end{figure}

\begin{table}[H]
    \centering
    \begin{tabular}{|c|c|c|c|}
    \hline
        &$U_c$& $U_c^{-1}$ &   $\pi_y$\\
        \hline
        Fidelity & $F_s=0.96^*$ & $F_s=0.96^*$   &  $F_g=0.98$\\
        \hline
        Rabi Frequency & $8.0$ & $8.0$      & $15.0$\\
        (MHz) &   &      &    \\
        \hline
        $t_1$ (ns) & 83.0 &27.8     &33.3\\
        \hline
        $t_2$ (ns) & 70.5 & 39.1    & 33.3 \\
        \hline
        $t_3$ (ns) & 28.6   & 91.2   & 0\\
    \hline
    $\phi_1$ ($^{\circ} $)  &  0.0  & 174.4       &  0.0\\
    \hline
$\phi_2$ ($^{\circ} $) & 179.8   & 358.0      & 90.0\\
    \hline
$\phi_3$ ($^{\circ} $) &  90.0   & 90.0     & -\\
    \hline
$\tau_0$ (ns)  &  0  & 0    & 147.4\\
    \hline    
$\tau_1$ (ns) &  525.6   & 766.7      & 1197.3\\
    \hline
$\tau_2$ (ns) &  309.9   & 791.2     & 1375.7\\
    \hline    
$\tau_3$ (ns) & 756.1 & 708.0    & 0\\
    \hline        
    \end{tabular}
    \caption{Parameters in for the unitary operations in NV-NV pair 2. (*Obtained from the parameters that are estimated in the ESR Ramsey experiment.)}
    \label{EM:tab:opt_params2}
\end{table}
{\it Measurement of the FID of $~^{15}\mathrm{N}$.--}\label{EM:FID}
In Fig. \ref{EM:figdiag}(a-b), we illustrate the pulse sequence and the graphic presentation for measuring $^{15}\mathrm{N}$ FID \cite{PhysRevA.78.010303,PhysRevApplied.12.064047}. 
The parameters of the misalignment angle of the two NV pairs are given in Table \ref{EM:tab:2pairs}.

\begin{table}[b]
    \centering
    \begin{tabular}{|c|c|c|}
    \hline
        &NV-NV Pair 1 &NV-NV Pair 2\\
        \hline
         $|\vec{B}| (G)$ & 86 & 80\\
        \hline
        $\theta_A$ ($^{\circ}$)& 71 & 74 \\
    \hline
     $\theta_B$ ($^{\circ}$) & 16 & 46 \\
        \hline
        $\theta$ ($^{\circ}$)& 89 & 87\\
    \hline
    $\Delta_{\perp}$ (MHz) & 0.536 & 0.422\\
        \hline
    $\Delta_{\parallel}$ (MHz)& 3.00 & 2.84\\
    \hline
    \end{tabular}
    \caption{Parameters for the  NV-NV pairs 1 and 2. }
    \label{EM:tab:2pairs}
\end{table}

Operation $U_c$, implemented by the MW pulse sequence shown in Fig. 1 (d)  in the main text with parameters listed in Table \ref{EM:tab:opt_params} and \ref{EM:tab:opt_params2}, creates state 
\begin{equation}
    \rho_c= [\ket{0} \bra{0} \otimes \ket{s_0}\bra{s_0} + \frac{1}{2}\ket{-1}\bra{-1} \otimes \ket{s_-}\bra{s_-}]\label{rhoN1}
\end{equation}
from the initial state 
\begin{equation}
    \rho_{0}=\ket{0} \bra{0} \otimes E/2    \label{EM:rhoini}
\end{equation}
prepared by a laser pulse.  
Here $|s_0\rangle$ and $|s_-\rangle$ denote the superpositions as $|s_0\rangle=(\ket{g_+} +\ket{g_-})/\sqrt{2}$ in $m_s = 0$ and $|s_-\rangle=(\ket{\uparrow}+ \ket{\downarrow})\sqrt{2}$ in $m_s = -1$ electron spin states. 
 Then $\rho_{c}$ evolves
freely for a time $\tau$ to state $\rho(\tau)$. 
$U_c^{-1}$ converts the final coherence in $\rho(\tau)$
back to population of $m_{S}=0$, so that a second laser pulse can generate a signal proportional
to $[\cos(2\pi\nu_{-1}^{N}\tau)+\cos(2\pi\nu_{0}^{N}\tau)]/8+1/4$. 
\begin{figure}[H]
\centering{}\includegraphics[width=1\columnwidth]{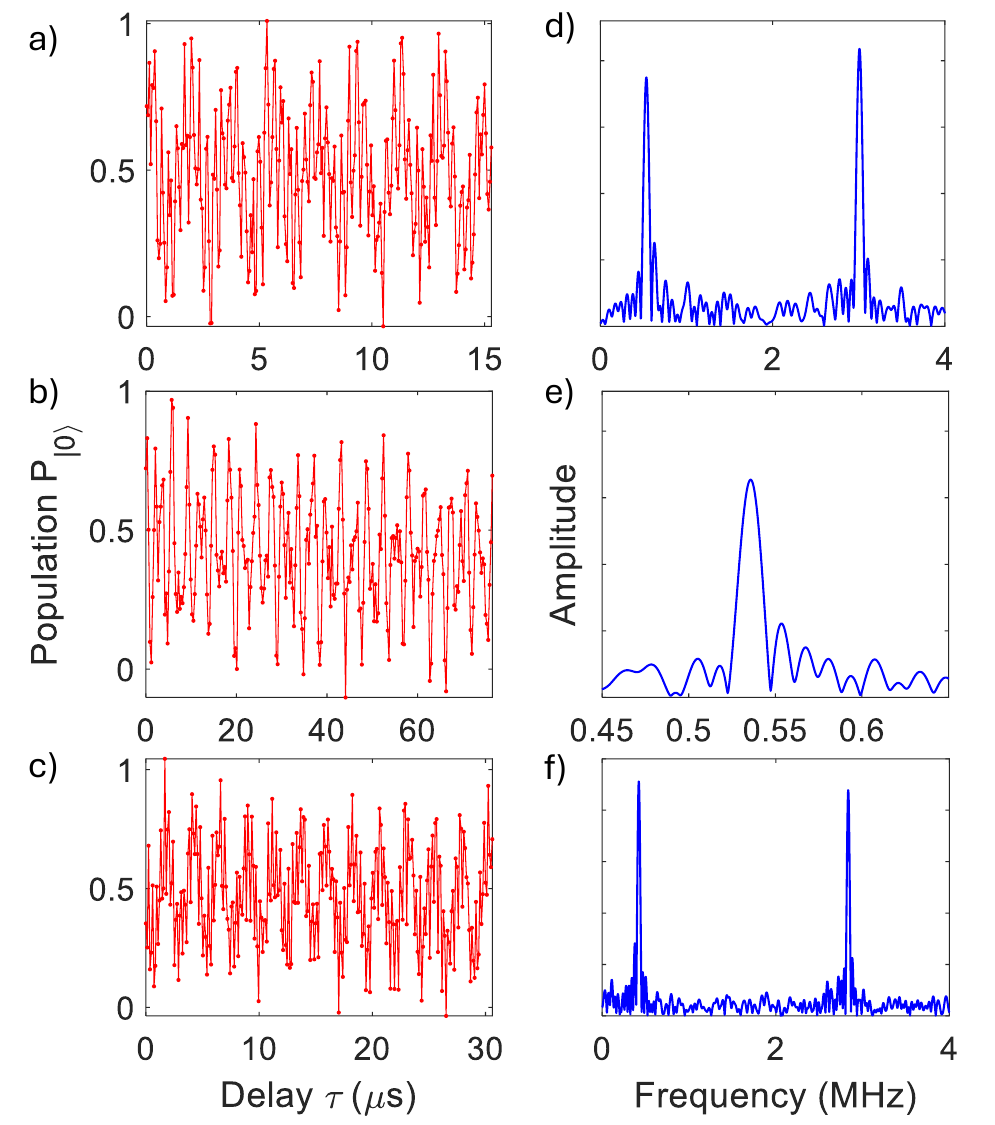 }
\caption{ (a-c) Experimentally measured  $^{15}\mathrm{N}$ FID. (d-f) The corresponding spectra
obtained by the Fourier transformation. Results in (a-b) were obtained in NV-NV pair 1, where in (b) we measured a longer FID than (a), but with narrower spectral width only covering the transition $\nu^n_0$. The result in figure (c) was obtained in NV-NV pair 2.   
\label{EM:figdiag3} }
\end{figure}
In  Fig. \ref{EM:figdiag3} (a-c) we show the resulting  $^{15}\mathrm{N}$ FID and in (d-f) the corresponding spectra
obtained by the Fourier transformation. Results in (a-b) were obtained for NV-NV pair 1, and the result in figure (c) was obtained for NV-NV pair 2. From the peak positions in  the spectra (exact values in the main text) we can measure $\Delta_{\parallel}$ and $\Delta_{\perp}$ with higher precision than the values obtained from the Ramsey experiment of the electron spin. For example, in Fig. \ref{EM:figdiag3} (b), one finds that the FID can last up to around 80 $\mu$s. From the peak position for the NMR transition frequency $\nu_0^N$, we can obtain $\Delta_{\perp} = 0.536$ MHz, with the precision higher than that measured in ESR Ramsey experiment by more than 13 times.

\end{document}


\pagestyle{plain}  
\setcounter{page}{1}  
\setcounter{section}{0}  
\setcounter{figure}{0}  

\renewcommand{\thepage}{SM.\arabic{page}}  
\renewcommand{\thesection}{SM.\Roman{section}}  
\renewcommand{\thefigure}{SM.\arabic{figure}}
\renewcommand{\thetable}{SM.\Roman{table}}  

\title{Supplemental Material for "Efficient quantum control of the intrinsic nuclear spin in an NV-NV pair in diamond''}
\author{Roberto Sailer\,\orcidlink{0009-0005-9039-9426}}
\thanks{Contact / First Author: roberto.sailer@uni-ulm.de}
\affiliation{Institute for Quantum Optics, 
Universit\"{a}t Ulm, Albert-Einstein-Allee 11, 89081 Ulm, Germany.}
\affiliation{Center for Integrated Quantum Science and Technology, 
Albert-Einstein-Allee 11, 89081 Ulm, Germany.}
\author{Jingfu Zhang\,\orcidlink{0000-0002-5168-5885}}
\affiliation{Institute for Quantum Optics, 
Universit\"{a}t Ulm, Albert-Einstein-Allee 11, 89081 Ulm, Germany.}
\author{Genko Genov\,\orcidlink{0000-0002-4538-6686}}
\affiliation{Institute for Quantum Optics, 
Universit\"{a}t Ulm, Albert-Einstein-Allee 11, 89081 Ulm, Germany.}
\author{Tobias Spohn\,\orcidlink{0000-0001-8481-5044}}
\affiliation{Institute for Quantum Optics, 
Universit\"{a}t Ulm, Albert-Einstein-Allee 11, 89081 Ulm, Germany.}

\author{Shinobu Onoda\,\orcidlink{0000-0003-1425-0708}}
\affiliation{Takasaki Advanced Radiation Research Institute, National Institutes for Quantum Science
and Technology (QST), Takasaki, Gunma 370-1292, Japan}

\author{Fedor Jelezko\,\orcidlink{0000-0001-5759-3917}}
\affiliation{Institute for Quantum Optics, 
Universit\"{a}t Ulm, Albert-Einstein-Allee 11, 89081 Ulm, Germany.}
\affiliation{Center for Integrated Quantum Science and Technology, 
Albert-Einstein-Allee 11, 89081 Ulm, Germany.}
\begin{abstract}
This Supplementary Material (SM) provides further information to the main text. It includes a deeper description of the used model, the experiment and data analysis.
\end{abstract}
\maketitle

\section{ODMR of the NV-NV pair}\label{SM:ODMR_pair}

\begin{figure}[t]
\centering{}\includegraphics[width=0.7\columnwidth]{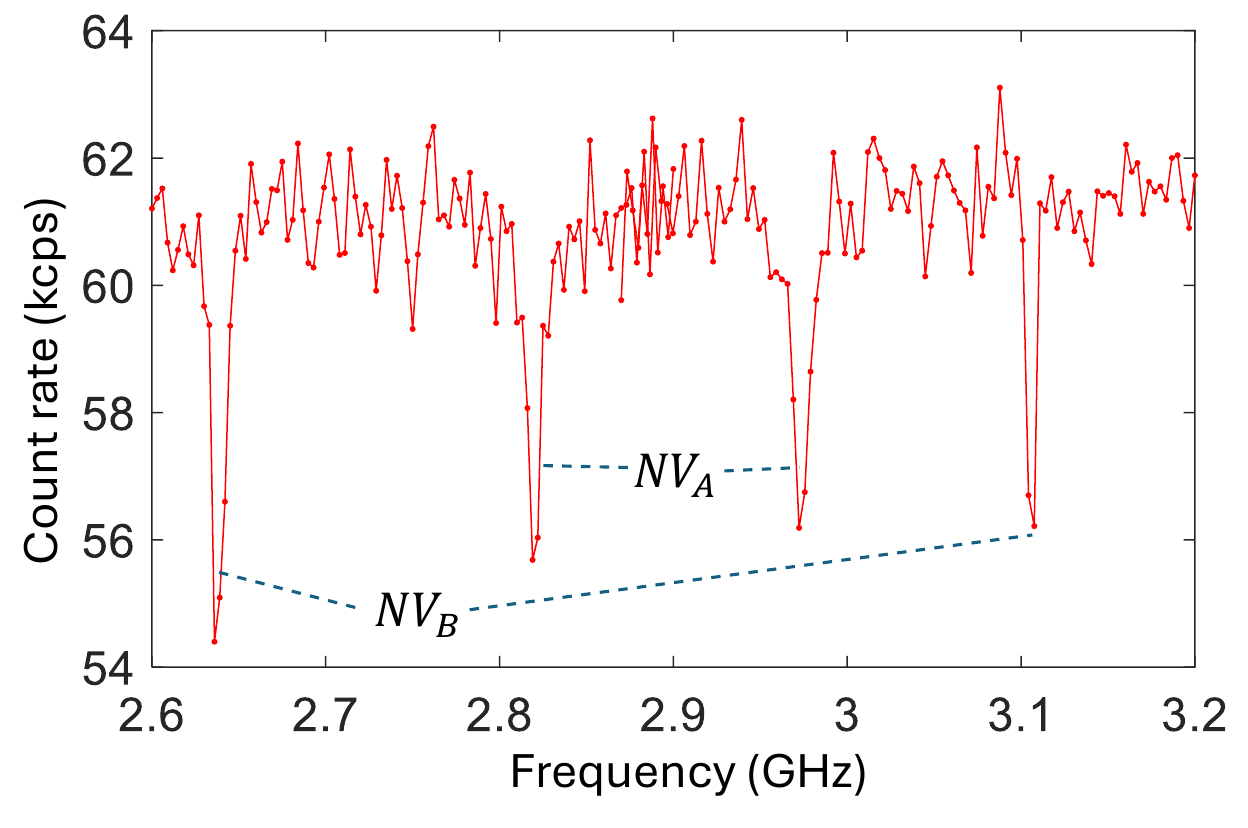}
\caption{ODMR measured in NV-NV pair 1, where the dashed lines indicate the NVs to which the resonant lines belong. } \label{fig_structure}
\end{figure}

In Fig. \ref{fig_structure} we show the continuous-wave Optically detected magnetic resonance spectrum (cw-ODMR) from NV-NV pair 1. Using the measured transition frequencies listed in Table \ref{tab:ODMR_values},  we obtain the misalignment as $\theta_A=71^{\circ}$ and $\theta_B=16^{\circ}$, where the existence of the strain $E$ is neglected ($E \approx 0$)  and the zerofield-splitting paramter $D$ is $2.87 ~\mathrm{GHz}$ \cite{balasubramanian2008nanoscale, Chen_2013}.

\section{Effective Hamiltonian}\label{SM:Eff_ham}

In this section, we provide details of the derivation of the effective Hamiltonian that describes the evolution of the coupled NV$_{A}$ and NV$_{B}$ system. We can label the Hamiltonian for the single electron spin of the NV$_{A}$ or NV$_{B}$ as $H_{NV_{A/B}}$ and the respective intrinsic nitrogen spin Hamiltonians as $H_{^{15}\mathrm{N}}$ or $H_{^{14}\mathrm{N}}$, which take the form   
\begin{align}
        H_{NV_{A/B}}/(2\pi) &= D S_{z,A/B}^2 \\
        &+ \gamma_e B[\cos(\theta_{A/B}) S_{z,A/B} + \sin(\theta_{A/B}) S_{x,A/B}]
    \label{eq:ham_sub_sys}
\end{align}

\begin{table}[t]
    \centering
    \begin{tabular}{|c|c|c|}
    \hline
       Transition &$NV_A$&$NV_B$\\
        \hline
          $m_s = 0 \leftrightarrow -1$ & 2.819 &2.636\\
        \hline
        $m_s = 0 \leftrightarrow 1$& 2.972&3.108\\
    \hline
    \end{tabular}
    \caption{Transition frequencies in GHz, measured in the ODMR experiment in Fig. \ref{fig_structure}. }
    \label{tab:ODMR_values}
\end{table}

\begin{equation}
        H_{^{14}\mathrm{N}}/(2\pi) = Q I^2_{z,^{14}\mathrm{N}} + \gamma_{^{14}\mathrm{N}} B [\cos(\theta_{B}) I_{z,^{14}\mathrm{N}}  + \sin(\theta_{B}) I_{x,^{14}\mathrm{N}}]
\end{equation}

\begin{equation}
        H_{^{15}\mathrm{N}}/(2\pi) =  \gamma_{^{15}\mathrm{N}} B [\cos(\theta_{A}) I_{z,^{15}\mathrm{N}}  + \sin(\theta_{A}) I_{x,^{15}\mathrm{N}}],
    \label{eq:ham_15N}
\end{equation}
where $\theta_A$ ($\theta_B$) is the misalignment angle of the applied static bias magnetic field from the symmetry axis of the NV$_{A}$ (NV$_{B}$) center \cite{PhysRevX.15.021069}. All other parameters and their values are described in  Table \ref{tab:Ham_params}. 
The total Hamiltonian of the system without microwave (MW) driving is given by 
\begin{eqnarray}
    H_{tot}/(2\pi) 
         &=& (H_{NV_{A}} +H_{NV_{B}} + H_{^{14}\mathrm{N}}+H_{^{15}\mathrm{N}})/(2\pi)  \nonumber\\ \nonumber
        &+& A_{dip}S_{z,A}S_{z,B} \\\nonumber
        &+& A_{\parallel,^{14}\mathrm{N}} S_{z,B}I_{z,^{14}\mathrm{N}} + A_{\perp,^{14}\mathrm{N}}(S_{x,B} I_{x,^{14}\mathrm{N}}+S_{y,B}I_{y,^{14}\mathrm{N}}) \\ \nonumber
        &+& A_{\parallel,^{15}\mathrm{N}} S_{z,A}I_{z,^{15}\mathrm{N}} \nonumber\\ 
        &+& A_{\perp,^{15}\mathrm{N}}(S_{x,A} I_{x,^{15}\mathrm{N}}+S_{y,A}I_{y,^{15}\mathrm{N}}).
\end{eqnarray}

\subsection{Subsystem of 3 qubits and 1 qutrit}\label{SM:sub_sysNV_pair}
We consider the subspace of the $m_s=0$ and $m_s=-1$ electron spin states of the two NV centers (see also in the main text). 
We also move to the the multiple rotating frame, described by  \cite{10.1098/rspa.1998.0170,Dolde2014,RevModPhys.76.1037}
\begin{eqnarray}
 U_{mT}(t)& = & e^{-i2\pi \nu^e_A s_{z,A}t}e^{-i2\pi \nu^e_B s_{z,B}t}e^{-i2\pi H_{14N}t}
\end{eqnarray}\label{mulrot}
and obtain the effective Hamiltonian in the rotating frame in the subspace of the $m_s=0$ and $m_s=-1$ electron spin states 
\begin{eqnarray}
 H/(2\pi)& = & A_{\parallel,14N}s_{z,B}I_{z,^{14}\mathrm{N}}+A_{dip}s_{z,A}s_{z,B} \nonumber \\ 
 & + &H_{NV_A,^{15}\mathrm{N}}/(2\pi) \label{Ham4}
\end{eqnarray}
where $H_{NV_A,^{15}\mathrm{N}}/(2\pi)$ is defined in Eq. \textcolor{blue}{2} in the  main text, and $s_{z,A/B}$ denotes the pseudo-spin 1/2 operator for NV$_{A/B}$ in states $m_S=0$ and $m_S=-1$, defined as Eq. \textcolor{blue}{1} in the main text. We provide more details about the derivation and the effective Hamiltonian's elements below. 

\begin{table}[t]
    \centering
    \begin{tabular}{|c|c|c|}
    \hline
        &Meaning&Value\\
        \hline
        $D$ & Zero field splitting for NV & 2.87 GHz \\
        \hline
        $Q$ & quadrupolar splitting &4.95 MHz\\
        \hline
        $\gamma_e$  & gyromagnetic ratio for electron spin   & 28 GHz/T  \\
    \hline
    $\gamma_{^{14}\mathrm{N}}$  & gyromagnetic ratio $^{14}\mathrm{N}$   & 3.08 MHz/T  \\
    \hline
$\gamma_{^{15}\mathrm{N}}$  & gyromagnetic ratio $^{15}\mathrm{N}$   & 4.32 MHz/T  \\
    \hline
$A_{\parallel,^{14}\mathrm{N}}$  & hyperfine coupling along NV axis for  $^{14}\mathrm{N}$    & 2.16 MHz  \\
    \hline
 & hyperfine coupling     & \\
    $A_{\perp,^{14}\mathrm{N}}$  & perpendicular to NV axis for  $^{14}\mathrm{N}$    & 2.6 MHz  \\
    \hline 
$A_{\parallel,^{15}\mathrm{N}}$  & hyperfine coupling along NV axis for  $^{15}\mathrm{N}$    & 3.0 MHz  \\
    \hline
  & hyperfine coupling     &   \\ 
$A_{\perp,^{15}\mathrm{N}}$  &  perpendicular to NV axis for  $^{15}\mathrm{N}$    & 3.6 MHz  \\
    \hline   
$A_{dip}$  & dipolar coupling between NVs  & 14.6 kHz (pair 1) \\

  &   & 25.7 kHz (pair 2) \\
    \hline            
    \end{tabular}
    \caption{Parameters in the Hamiltonian of the system\cite{doherty2013nitrogen}. Here we only care about the absolute value of the parameters. In our work the disputabtle signs are not relevant.}
    \label{tab:Ham_params}
\end{table}

\subsection{$^{15}\mathrm{N}$ in $m_S =\mp1$-subspace}\label{SM:subhamMSmin1}
We apply Van Vleck perturbation theory, similarly to Ref. \cite{Buergler2023}, and transform the Hamiltonian of the NV$_A$ and its $^{15}\mathrm{N}$ nuclear spin, taking their hyperfine interaction into account. We obtain the effective Hamiltonian of $^{15}\mathrm{N}$ in the $m_S =\mp1$-subspaces, i.e., when the NV$_A$ electron spin is in one of the states $|\mp1\rangle$, which takes the form  
\begin{equation}
 \begin{split}
    &H^{m_S = \mp1}_{^{15}\mathrm{N},eff} = \begin{pmatrix}
        D +B_{\parallel}\left(\frac{\gamma_I}{2}\mp\gamma_e\right)&0\\
        0&D- B_{\parallel}\left(\frac{\gamma_I}{2}\pm \gamma_e \right)
    \end{pmatrix}\\
    &+ \begin{pmatrix}
        \mp \frac{A_{\parallel}}{2}  + \frac{X^{m_S = \mp1}}{2} & \frac{B_{\perp} \gamma_I}{2} + \frac{X^{m_S = \mp1}_2}{4}\\
        \frac{B_{\perp} \gamma_I}{2} + \frac{X^{m_S = \mp1}_2}{4}&  \pm \frac{A_{\parallel}}{2} + \frac{X^{m_S = \mp1}_3}{2}
    \end{pmatrix}
    \end{split}
\end{equation}

with $\gamma_I=\gamma_{^{15}\mathrm{N}}$, $B_{\parallel}=B\cos(\theta_A)$, $B_{\perp}=B\sin(\theta_A)$ and 
\begin{align}
    &X^{m_S = \mp1} = \frac{B_{\perp}^2 \gamma_e^2}{D\mp \frac{A_{\parallel}}{2}\mp B_{\parallel}\gamma_e} + \frac{A_{\perp}^2}{D\mp\frac{A_{\parallel}}{2}+ B_{\parallel}(\gamma_I\mp\gamma_e)}\nonumber \\
    &X^{m_S = \mp 1}_2=\frac{A_{\perp}B_{\perp}\gamma_e}{D\pm\frac{A_{\parallel}}{2}\mp B_{\parallel}\gamma_e}+\frac{A_{\perp}B_{\perp}\gamma_e}{D \mp \frac{A_{\parallel}}{2}\pm B_{\parallel}(\gamma_I\mp\gamma_e)}\nonumber\\
    &X^{m_S = \mp 1}_3 = \frac{B_{\perp}^2 \gamma_e^2}{D\pm \frac{A_{\parallel}}{2}\mp B_{\parallel}\gamma_e}.\nonumber
\end{align}
 Under the conditions $\gamma_{e} \gg \gamma_I$ with $\gamma_I \pm \gamma_e \approx \pm \gamma_e$, we can  write the Hamiltonian as

\begin{equation}
    \begin{split}
    &H^{m_S = \mp 1}_{^{15}\mathrm{N},eff} \approx 
    \begin{pmatrix}
       D\mp \frac{A_{\parallel}}{2} \mp B_{\parallel}\gamma_e + \frac{X^{m_S = \mp 1}}{2}& \frac{B_{\perp} \gamma_I}{2} + \frac{X^{m_S = \mp 1}_2}{4}\\
       \frac{B_{\perp} \gamma_I}{2} + \frac{X^{m_S = \mp 1}_2}{4}&  D \pm \frac{A_{\parallel}}{2} \mp B_{\parallel} \gamma_e  + \frac{X^{m_S = \mp 1}_3}{2}
    \end{pmatrix}\\
    &= \begin{pmatrix}
       \mp \frac{A_{\parallel}}{2} + \frac{X^{m_S = \mp 1}}{2}& \frac{B_{\perp} \gamma_I}{2} + \frac{X^{m_S = \mp 1}_2}{4}\\
       \frac{B_{\perp} \gamma_I}{2} + \frac{X^{m_S = \mp 1}_2}{4}& \pm \frac{A_{\parallel}}{2} + \frac{X^{m_S = \mp 1}_3}{2}
    \end{pmatrix}+ (D \mp B_{\parallel}\gamma_e)E_2
    \end{split}
\end{equation}
where $E_2$ denotes an identity operator. Since the term $(D-B_{\parallel}\gamma_{e}) E_2$ is an constant term for the nuclear eigenstates in this subspace, it's handled as an offset and does not play a role during the spectroscopic measurements by nuclear FID. From this consideration the other condition is given by $D \gg A_{\parallel}$, which simplifies the Hamiltonian to this form

\begin{equation}
    \begin{split}
    &H^{m_S = \mp 1}_{^{15}\mathrm{N},eff} \approx \\
    &\begin{pmatrix}
       \mp \frac{A_{\parallel}}{2} + \frac{\tilde{X}^{m_S = \mp 1}}{2}& \frac{B_{\perp} \gamma_I}{2} + \frac{\tilde{X}_{2}^{m_S = \mp 1}}{4}\\
       \frac{B_{\perp} \gamma_I}{2} + \frac{\tilde{X}_{2}^{m_S = \mp 1}}{4}& \pm \frac{A_{\parallel}}{2} + \frac{\tilde{X}_{3}^{m_S = \mp 1}}{2}
    \end{pmatrix}
    \end{split}
\end{equation}
with
\begin{align}
    &\tilde{X}^{m_S = \mp 1} = \frac{B_{\perp}^2 \gamma_e^2}{D\mp B_{\parallel}\gamma_e}+\frac{A_{\perp}^2}{D \pm B_{\parallel}\gamma_e}\nonumber \\
    &\tilde{X}_{2}^{m_S = \mp 1}= \frac{2A_{\perp}B_{\perp}\gamma_e}{D\mp B_{\parallel}\gamma_e} \nonumber \\
    &\tilde{X}_{3}^{m_S = \mp 1}= \frac{B_{\perp}^2 \gamma_e^2}{D\mp B_{\parallel}\gamma_e}. \nonumber
\end{align}
In the case of low field, e.g., $|B|<100$ G, we have 
 $D \mp B_{\parallel}\gamma_{e} \gg A_{\perp},\gamma_eB_{\perp}$, and we therefore the terms $\tilde{X}^{m_S = -1},\tilde{X}_{2}^{m_S = \mp 1}$ and $\tilde{X}_{3}^{m_S = \mp 1}$ can be approximated to 
\begin{align}
    &\tilde{X}^{m_S = \mp 1} \approx \tilde{X}^{m_S = \mp 1}_2\approx\tilde{X}^{m_S = \mp 1}_3\approx0\nonumber 
\end{align}
The resulting Hamiltonian in the $|\mp 1\rangle\langle \mp 1|$ subspace is then given by $H^{m_S = \mp 1}_{^{15}\mathrm{N},eff}=\mp \Delta_{\parallel} I_z$ with $\Delta_{\parallel} \approx A_{\parallel}$.

\subsection{$^{15}\mathrm{N}$ in $m_S =0$-subspace.} \label{SM:subhamMS0}
We apply now Van Vleck perturbation theory, similarly to Ref. \cite{Buergler2023}, for the calculation of the Hamiltonian elements in the $m_S = 0$-subspace. We obtain the effective Hamiltonian $H^{m_S = 0}_{^{15}\mathrm{N},eff}$ in the following form
\begin{equation}
     H^{m_S = 0}_{^{15}\mathrm{N},eff} = 
    \begin{pmatrix}
         \frac{\gamma_I B_{\parallel}}{2} + X^{m_S = 0}& \frac{\gamma_I B_{\perp}}{2}+ X_2^{m_S = 0}\\
        \frac{\gamma_I B_{\perp}}{2}+ X_2^{m_S = 0}& -\frac{\gamma_I B_{\parallel}}{2}+ X_3^{m_S = 0}
    \end{pmatrix}
\end{equation}

with 

\begin{align}
    X^{m_S = 0} &= \frac{A^2_{\perp}}{A_{\parallel}-2D+2B_{\parallel}(\gamma_I -\gamma_e)} \nonumber\\
    &+ \frac{4\gamma^2_e B^2_{\perp}D}{(A_{\parallel}-2D+2\gamma_e B_{\parallel})(A_{\parallel}+2D+2\gamma_e B_{\parallel})}\nonumber \\
    X_2^{m_S = 0} &= \frac{\gamma_e B_{\perp}A_{\perp}}{2} \Big( \frac{1}{A_{\parallel}-2D+2\gamma_e B_{\parallel}}\nonumber\\ 
    &+  \frac{1}{A_{\parallel}-2D-2\gamma_e B_{\parallel}}+\frac{1}{A_{\parallel}-2D+2 B_{\parallel}(\gamma_e-\gamma_I)} \nonumber\\
    &+\frac{1}{A_{\parallel}-2D-2 B_{\parallel}(\gamma_e-\gamma_I)}\Big)\nonumber\\
    X_3^{m_S = 0} &= \frac{A^2_{\perp}}{A_{\parallel}-2D-2B_{\parallel}(\gamma_I -\gamma_e)} \nonumber\\
    &+ \frac{4\gamma^2_e B^2_{\perp}D}{(A_{\parallel}-2D-2\gamma_e B_{\parallel})(A_{\parallel}+2D-2\gamma_e B_{\parallel})}
\end{align}

With the conditions $\gamma_I \ll \gamma_e$ and $D\gg A_{\parallel}$ $H^{m_S = 0}_{^{15}\mathrm{N},eff}$ can be simplified to

\begin{equation}
 \begin{split}
    H^{m_S = 0}_{^{15}\mathrm{N},eff} &\approx \\
    & \begin{pmatrix}
         \frac{\gamma_I B_{\parallel}}{2} + \tilde{X}^{m_S = 0}& \frac{\gamma_I B_{\perp}}{2}+ \tilde{X}_2^{m_S = 0}\\
        \frac{\gamma_I B_{\perp}}{2}+ \tilde{X}_2^{m_S = 0}& -\frac{\gamma_I B_{\parallel}}{2}+ \tilde{X}_3^{m_S = 0}
    \end{pmatrix}
    \end{split}
\end{equation}
with
\begin{align}
    &\tilde{X}^{m_S = 0} = \frac{A^2_{\perp}\gamma_e B_{\parallel}}{\gamma^2_e B^2_{\parallel}-D^2}+\frac{-D-2D\gamma^2_e B^2_{\perp}}{\gamma^2_e B^2_{\parallel}-D^2}\nonumber \\
    &\tilde{X}_2^{m_S = 0} = -\frac{2\gamma_e B_{\perp}A_{\perp}D}{D^2 -\gamma^2_e B_{\parallel}^2}\nonumber\\
    &\tilde{X}_3^{m_S = 0} = \frac{-A^2_{\perp}\gamma_e B_{\parallel}}{\gamma^2_e B^2_{\parallel}-D^2} +\frac{-D-2D\gamma^2_e B^2_{\perp}}{\gamma^2_e B^2_{\parallel}-D^2}
\end{align}

Since the term $\frac{-D-2D\gamma^2_e B^2_{\perp}}{\gamma^2_e B^2_{\parallel}-D^2}$ is only a energy offset, this can be ignored for the spectroscopic measurement. For low magnetic fields $|\vec{B}| <100~\mathrm{G}$ the condition $D \pm \gamma_e B_{\parallel} \gg A_{\perp}$ and $D \gg \gamma_e B_{\parallel}$ is valid. This gives us the structure
\begin{eqnarray}
    H^{m_S = 0}_{^{15}\mathrm{N},eff} \approx \nu^N_z I_z - \Delta_{\perp}I_x
\end{eqnarray}
with 
\begin{equation}
    \begin{split}
        \nu^N_z &= \gamma_I B_{\parallel} + \frac{2A^2_{\perp}\gamma_e B_{\parallel}}{\gamma^2_e B^2_{\parallel}-D^2}\approx\gamma_I B_{\parallel}\\
        \Delta_{\perp} &\approx \frac{2\gamma_e B_{\perp}A_{\perp}D}{D^2 -\gamma^2_e B_{\parallel}^2} \approx \frac{2\gamma_e B_{\perp}A_{\perp}}{D}
    \end{split}
\end{equation}

Finally, the resulting Hamiltonian in the reduced $m_s=0$ and $m_s=-1$ subspace takes the form 
\begin{equation}
    H_{\mathrm{NV}_A,^{15}\mathrm{N}}/(2\pi)= \ket{0}\bra{0}(\nu^N_z I_z - \Delta_{\perp}I_x) - \ket{-1} \bra{-1} \Delta_{\parallel}I_z, \label{ham15N_minus}
\end{equation}
where in the main text we stated it with an opposite sign for simplicity of presentation and without loss of generality. From the measurements these two situations are indistinguishable.

\section {Design of an indirect $\pi_y$ rotation on the $^{15}\mathrm{N}$ nuclear spin}\label{SM:design_pi_y}

To implement efficient indirect control one needs the possibility to apply a $\pi_y$ pulse rotation on the $^{15}\mathrm{N}$ nuclear spin, e.g., to refocus its evolution. 
The underlying physical mechanism of the indirect $\pi_y$ rotation can be understood by analyzing the dynamics, governed by Eq. \textcolor{blue}{2} in main text \cite{PhysRevA.76.032326,PhysRevA.78.010303}. It is evident that when the NV electron spin is in state $|0\rangle$, the nuclear spin Hamiltonian is given by $\approx \Delta_\perp I_x$ (as $\Delta_\perp \gg \nu_z$), i.e., a rotation around the $x$ axis of the Bloch sphere of the nuclear spin (see Fig. \textcolor{blue}{1}(d) in the main text). Then, when the electron spin is in state $|-1\rangle$, the nuclear spin Hamiltonian becomes $\approx \Delta_{\parallel} I_z$, i.e., a rotation around the $z$ axis of the Bloch sphere.

 One can use the control of the NV electron spin to generate indirectly the desired dynamics of the nuclear spin. To design an effective $\pi$ rotation around the $y$ axis of the nuclear spin Bloch sphere by applying subsequent $\pi_x-\pi_z$ rotations. For example, if the NV electron spin is initially in state $|0\rangle$, we can just wait for time $t_1=(1/2)/\Delta_{\perp}$ to implement the $\pi_x$ pulse on the nuclear spin. Then we apply a microwave $\pi$ pulse to transfer the electron spin to state $|-1\rangle$. To implement the $\pi_z$ rotation on the nuclear spin we just have to wait then $t_2=(k+1/2)/\Delta_{\parallel},k\in \mathbbm{Z}$ and then apply another microwave $\pi$ pulse to revert back the electron spin to $|0\rangle$. The $\pi_z$ and $\pi_x$ rotations of the nuclear spin can also be done in opposite order. This will result in a $\pi_y$ rotation of the nuclear spin state for the particular initial state of the electron spin. 

 To ensure that the nuclear $\pi_y$ rotation on the nuclear spin works for any initial state of the electron spin, we require that the durations of the $\pi_x$ and $\pi_z$ rotations are approximately the same. As $\Delta_{\parallel}\approx5\Delta_{\perp}$, the $\pi_y$ rotation on the nuclear spin should consist of $\pi_x$ and $(5\pi)_z$ rotations, which have approximately the same duration. The resulting nuclear spin rotation has slightly imperfect fidelity as $\Delta_{\parallel}\approx5\Delta_{\perp}$ only approximately but its performance can be improved by optimizing the positions of the microwave pulses and the free evolution times by optimal control, as shown in the main text. 

\section {Robustness of the optimal control sequences}

\begin{figure}[t]
\centering{}\includegraphics[width=1\columnwidth]{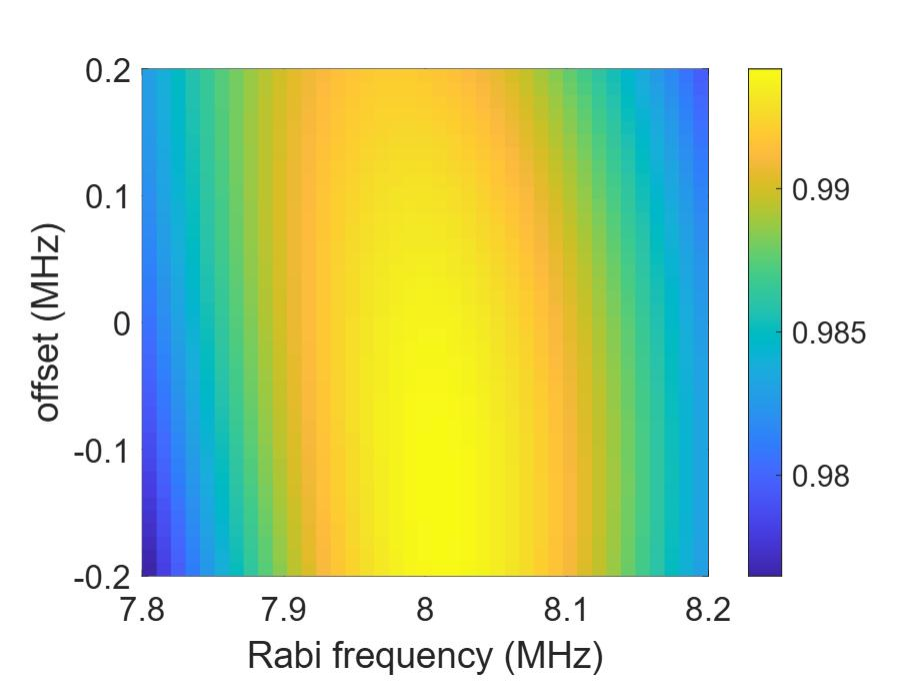}
\caption{The fidelity $F_s$ for $U_p$ against the fluctuations of the MW Rabi frequency and transition offset of the electron spin. 
\label{robust} }
\end{figure}

\begin{figure}[t]
\centering{}\includegraphics[width=1\columnwidth]{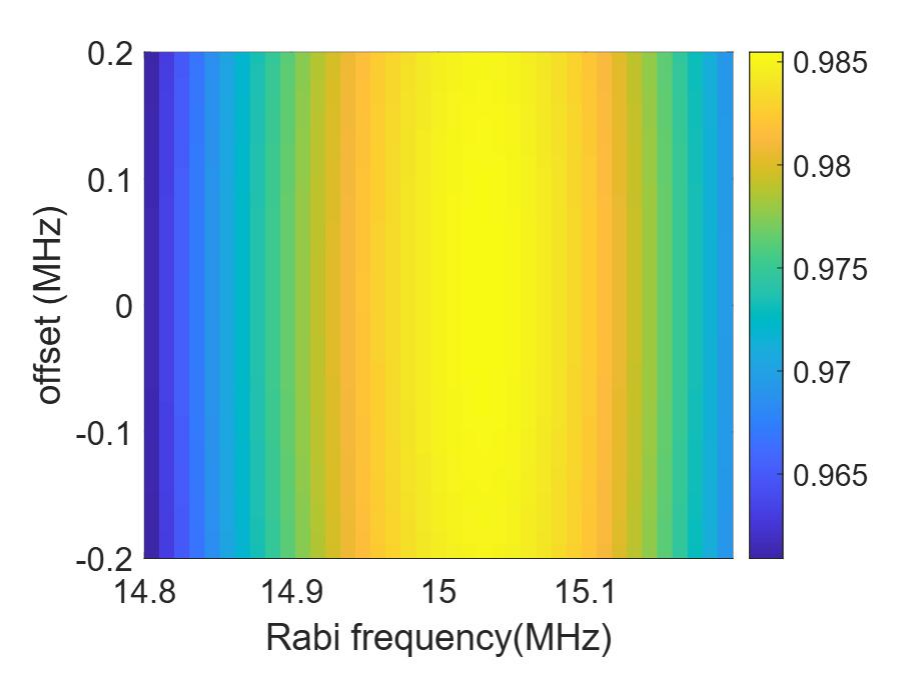}
\caption{The fidelity $F_g$ for $\pi_y$ in NV-NV pair 2 against the fluctuations of the MW Rabi frequency and transition offset of the electron spin. 
\label{robust2} }
\end{figure}

In this section we present numerical simulations, which demonstrate the robustness of the optimal control sequences vs. Rabi frequency and microwave detuning offset. Specifically, Fig. \ref{robust} shows the fidelity of the $U_p$ protocol vs. these two parameters. In addition, Fig. \ref{robust2} of the optimal control $\pi_y$ protocol. It is evident that both protocols allow for significant detuning offsets of the order of $400$ kHz, and Rabi frequency offset of around $200$ kHz, which should be sufficient for the experiments.

\section {Additional results}

\subsection{Quantization angle of the nuclear spin in electron state $m_S=0$}\label{SM:quant_angle}
\begin{figure}[t]
    \centering
    \includegraphics[width=1\linewidth]{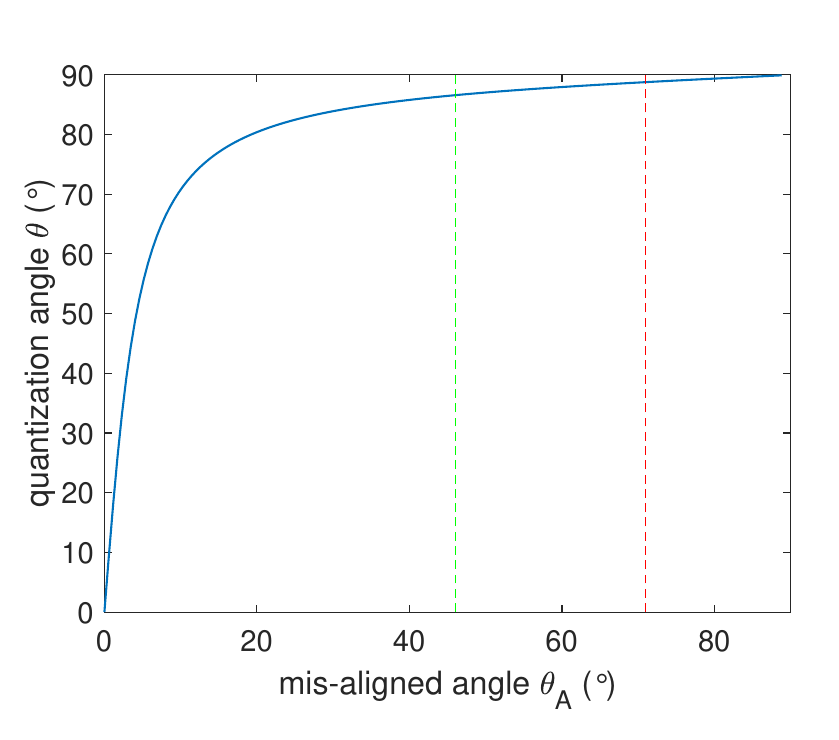}
    \caption{Dependence of quantization angle $\theta$ on mis-aligned angle $\theta_A$. The red and green dashed lines indicate $\theta_A$ for NV-NV pairs 1 and 2, respectively.  }
    \label{fig:quanti}
\end{figure}

In Fig. \ref{fig:quanti}, we illustrate the quantization angle $\theta$ changing with the misaligned angle $\theta_A$, where the red and green dashed lines indicate $\theta_A$ for NV-NV pairs 1 and 2, respectively. 

\subsection{Signal normalization} \label{SM:sign_norm}

\begin{figure}[t]
\centering{}\includegraphics[width=1\columnwidth]{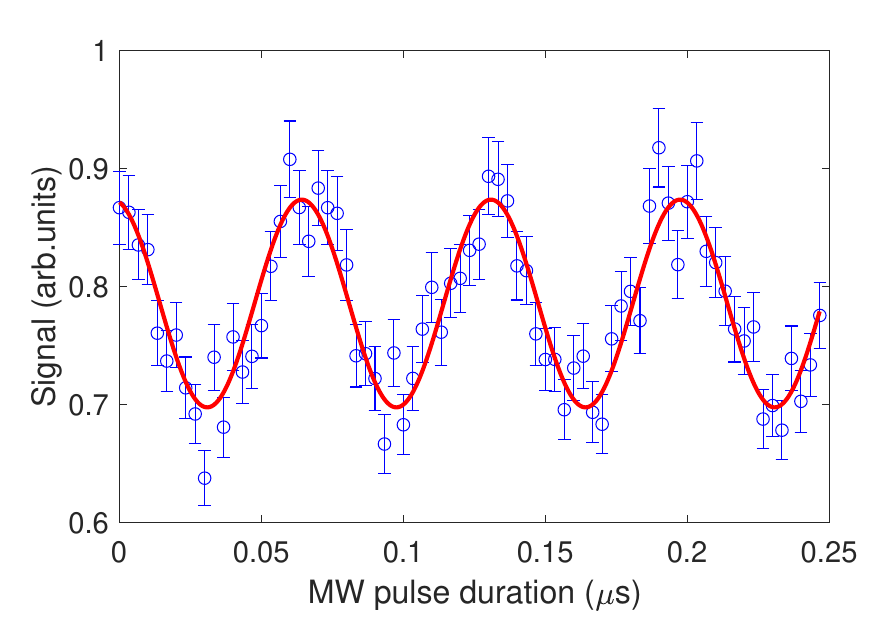}
\caption{ Rabi oscillations between the electron spin states $|0\rangle$ and
$|-1\rangle$ in NV$_A$. 
\label{figRabih} }
\end{figure}

We use a laser pulse to initialize the electron
spin in NV$_A$ (or  NV$_B$) into the state with most of the population in $m_{S}=0$ ($|0\rangle$)  \cite{Howard_2006,doherty2013nitrogen}. We can normalize of the measured signals from NV$_A$ using the Rabi oscillations between states $|0\rangle$ and $|-1\rangle$ (or $|1\rangle$) \cite{Suter201750,PhysRevLett.115.110502,zhang2025extendingmeasuringdephasingtimes}. 

In Fig. \ref{figRabih} we show the result of the  Rabi experiment. By fitting the data using a function 
\begin{eqnarray}
s(t_{MW}) & = & s_0+s_A\cos(2\pi\nu_{R}t_{MW})
 \label{eq:cr1}
\end{eqnarray}
where $t_{MW}$ denotes the duration of  MW pulse, and $\nu_{R}$ the Rabi frequency. We use the minimal value (background $s_0-s_A$) and amplitude $s_A$ of $s(t_{MW})$ to normalize the measured signal $s_M$  in the following experiment, for obtaining the population of state $|0\rangle$ as 
\begin{eqnarray}
P_{|0\rangle} & = & \frac{s_M-(s_0-s_A)}{2s_A}.
 \label{eq:cr2}
\end{eqnarray}

In this way, we have include the charge rate (about 0.7) in NV$^-$ for NV$_A$, but not for NV$_B$. Therefore we introduce the factor for the charge rate $r_B$ in the coherence 
in Eq. \textcolor{blue}{9} shown in the main text.

\subsection{XY4 experiment on NV$_A$}\label{SM:xy4}
\begin{figure}[t]
\begin{centering}  
\includegraphics[width=1\linewidth]{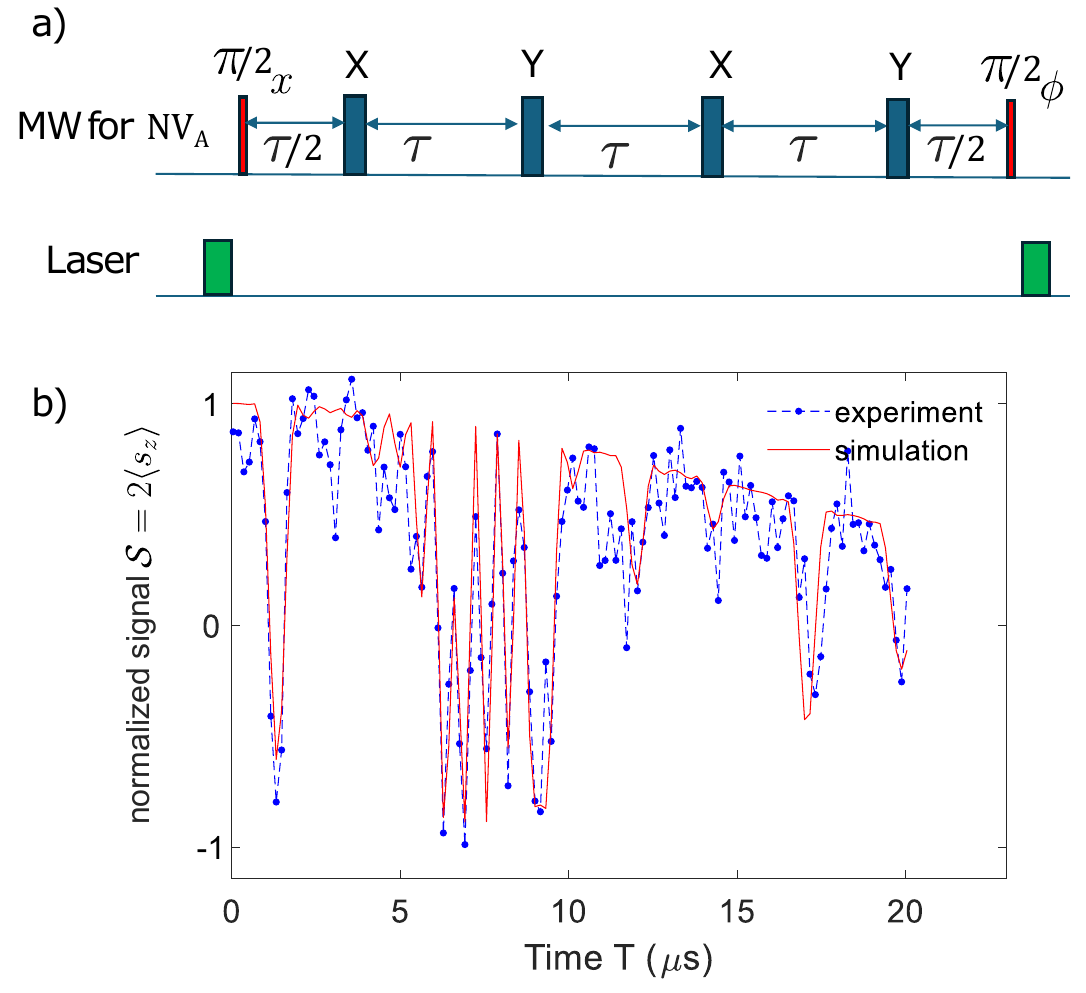}  
\par\end{centering}
\centering{}\caption{(a) Pulse sequence for the XY4 experiment for NV$_A$ in NV-NV pair 1. The first rectangle marked in red denotes MW $\pi/2$ pulse for creating coherence between NV$_A$ states $m_S=0$ and $m_S=-1$.  The rectangles marked in blue denotes the refocusing ($180^{\circ}$) pulses with different phase relations.  Here we used dynamical decoupling sequence (XY4) to extend the dephasing time NV$_A$ \cite{li1995importance}. The second $\pi/2$ pulse converts the coherence to the population of the electron spin, which can be detected by a laser detection pulse. As explained in the caption of Fig. \textcolor{blue}{3} in the main text, the phase $\phi$ is chosen as $\pm x$. (b) Results obtained in experiment and by simulation with parameters $\Delta_{\perp}=0.536$ MHz and $\Delta_{\parallel}=3.04$ MHz, where $T=4\tau$. The dips are caused by the hyperfine couplings between NV$_A$ and $^{15}\mathrm{N}$. }\label{XY4}
\end{figure}

In Fig. \ref{XY4}, we show the pulse sequence of the XY4 experiment for NV$_A$ in NV-NV pair 1 and  the results in experiment and by simulation. The dips in the signal are caused by the interactions between the NV$_A$ and $^{15}\mathrm{N}$. 

\begin{figure*}[t]
\includegraphics[width=1\textwidth]{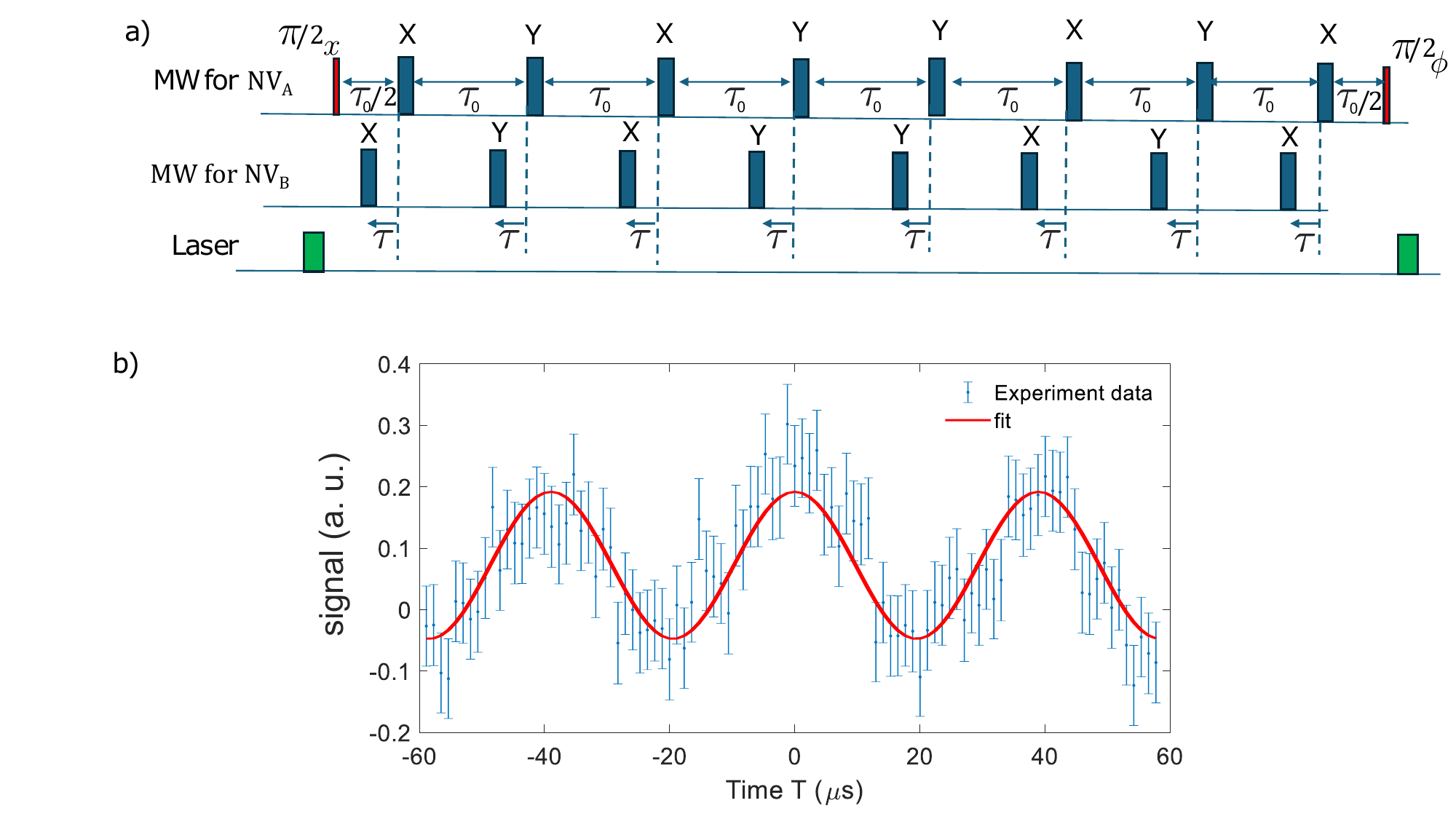}
\caption{Pulse sequence and results of DEER in NV-NV pair 2. (a) Pulse sequence, 
where we used the  dynamical decoupling sequence (XY8) to extend the dephasing time of the electron spin in NV$_A$.  
(b) The measured coherence from the sequence in figure (a), where $T=8\tau$. 
\label{figDEER}}
\end{figure*}
\subsection{DEER in the NV-NV pair}\label{SM:DEER_pair}
For the determination of the dipolar coupling between the electron spins of the NV-NV pair the standard double electron-electron resonance (DEER) experiment \cite{Grotz_2011,PhysRevX.15.021069}  is used, where the pulse sequence and results are shown in Fig. \ref{figDEER}. By fitting the data using function 
\begin{equation}
s(T)=b+a\cos(2\pi A_{dip}T). \label{DEERfit}
\end{equation}
Here $T=8\tau$ and $A_{dip}=25.7$ kHz for NV-NV pair 2, denoting the dipolar coupling between the two NVs. Since the coupling from $^{15}\mathrm{N}$ cannot be refocused by XY8 decoupling sequence, we have optimized $\tau_0$ to obtain sufficient the strength of the measured signal.

\subsection{More details in polarizing $^{15}\mathrm{N}$}\label{SM:Opt_cont_15N_Pol_N15}
\subsubsection {Fitting experiment data}
We fit the experimental data in Fig. \textcolor{blue}{2} (b) in then main text using the functions 
\begin{eqnarray}
 P_{|0,g_-\rangle}^{fit}& = & b_1-a_1e^{-t_p/\tau_1} + a_2e^{-t_p/\tau_2}  \\ 
 P_{|0,g_+\rangle}^{fit}& = &b_2-a_3e^{-t_p/\tau_3}  \\
 P_{tot}^{fit}& = & b_3-a_4e^{-t_p/\tau_4}
\end{eqnarray}\label{Pol_fit}
with the fitting parameters listed in Table \ref{tab:params_fit_pol}. 

\begin{table}[t]
    \centering
    \begin{tabular}{|c|c|c|c|c|c|c|c|c|c|c|}
    \hline
       $b_1$ & $b_2$ &  $b_3$  &  $a_1$ & $a_2$ & $a_3$ & $a_4$  & $\tau_1$ & $\tau_2$ & $\tau_3$ & $\tau_4$ \\
         &   &     &    &   &   &    &  ($\mu$s)&  ($\mu$s) &  ($\mu$s) &  ($\mu$s)\\
        \hline
    $0.50$ & $0.46$ &  $1.01$  &  $0.29$ & $0.30$ & $0.44$ & $0.51$  & $0.20$ & $1.46$ & $0.57$ & $0.22$\\
        \hline    
    \end{tabular}
    \caption{Parameters obtained in fitting the experiment data for polarizing 
    $^{15}\mathrm{N}$.}
    \label{tab:params_fit_pol}
\end{table}

\subsubsection{Experiment results for verifying the polarization transfer operation $U_p$}
\begin{figure}[t]
\centering{}\includegraphics[width=1\columnwidth]{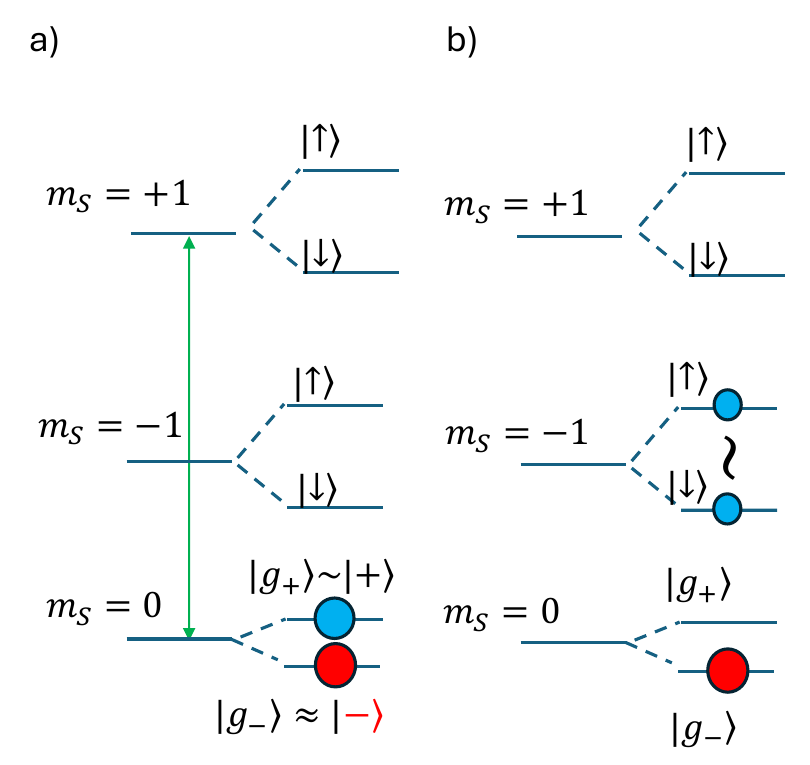}
\caption{Population distributions, where the non-zero populations are marked by the blue and red filled circles, for states $\rho_0$ and $\rho_p$, shown in diagrams (a-b), respectively.}\label{fig:Up} 
\end{figure}

\begin{figure}[t]
\centering{}\includegraphics[width=1\columnwidth]{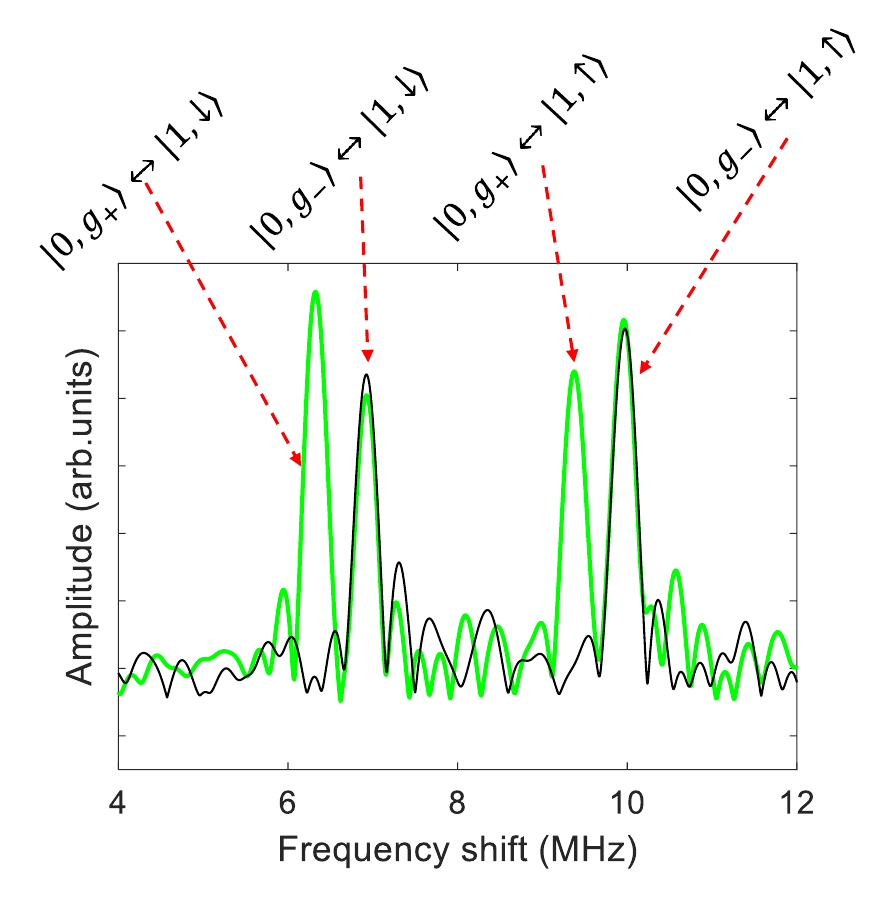}
\caption{ The spectra measured by Ramsey experiments when NV$_A$ lies in states $\rho_0$ (green curve) and $\rho_p$ (black curve). The MW pulses in the Ramsey experiments are detuned from transition between the states $m_S=0$ and $m_S=1$ [(green line with double arrows in Fig. \ref{fig:Up} (a)] by about 8 MHz.
\label{fig:Up2} }
\end{figure}

In Figs. \ref{fig:Up} and \ref{fig:Up2}, we illustrate the population distributions for states $\rho_0$ and $\rho_p$, and the spectra measured by Ramsey experiments when NV$_A$ lies in states $\rho_0$ (green curve) and $\rho_p$ (black curve), respectively. In the spectrum from state $\rho_p$,  the vanishing peaks from the transitions $|0,g_+\rangle\leftrightarrow|1,\uparrow\rangle$ and $|0,g_+\rangle\leftrightarrow|1,\downarrow\rangle$, and the overlaps of the peaks from $|0,g_-\rangle\leftrightarrow|1,\uparrow\rangle$ and $|0,g_-\rangle\leftrightarrow|1,\downarrow\rangle$ verify the population transfer between states $|0,g_+\rangle$ and $|-1,g_+\rangle$, illustrated in figure (b), noting that states 
\begin{equation}
    |g_{\pm}\rangle\approx |\pm \rangle=(\pm|\uparrow\rangle+|\downarrow\rangle)/\sqrt{2}.
\end{equation}

\subsection{Coherence detection}\label{SM:coh_detec}
In Fig. \ref{coupling}(a)  
in the main text the first laser initializes  NV$_A$ in state 
\begin{equation}
  \rho_0 = (E/2)+s_{z,A}.   \label{inital0}
\end{equation}
The first $\pi/2$ operation convert $\rho_0$ to \begin{equation}
  \rho_1 = (E/2)-s_{y,A}.   \label{inital1}
\end{equation}
Then $U_{dip}$ transforms $\rho_1$ to 
 \begin{equation}
  \rho_2 = (E/2)-[s_{y,A}\cos(\pi A_{dip}t)-2s_{x,A}s_{z,B}\sin(\pi A_{dip}t)].   \label{inital2}
\end{equation}
The detection $\pi/2_{\pm}$ pulses coverts $\rho_2$  to 
\begin{equation}
  \rho_3 = (E/2)-[\pm s_{z,A}\cos(\pi A_{dip}t)-2s_{x,A}s_{z,B}\sin(\pi A_{dip}t)].   \label{inital3}
\end{equation}
The measured signal strength   
\begin{equation}
  s_{\pm}=Tr\{(|0\rangle\langle 0 |)\rho_3\} = 0.5-[\pm 0.5\cos(\pi A_{dip}t)].   \label{inital4}
\end{equation}
The difference between $s_{\pm}$ encodes the coherence $c(t)$ of NV$_A$, and we obtain the normalized signal   
\begin{equation}
    \mathcal{S}^{th}(t)=2\langle s_z \rangle =\cos(\pi A_{dip}t),
\end{equation}
noting that the frequency of $\mathcal{S}^{th}(t)$ is $0.5A_{dip}$.

\subsection{Fidelity of $U_{dip}$ by simulation }\label{SM:fid_U}
\begin{figure}[t]
\centering{}\includegraphics[width=1\columnwidth]{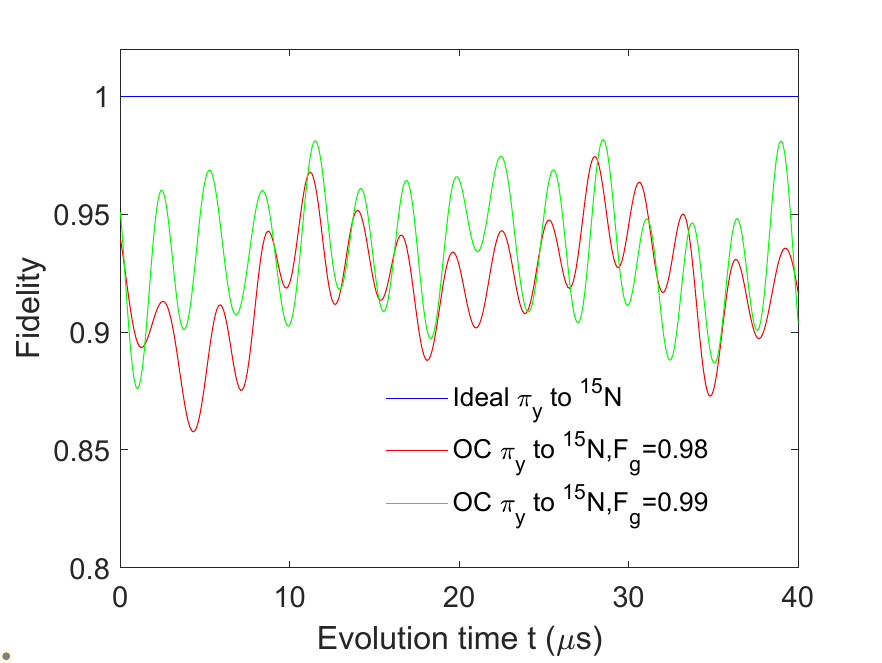}
\caption{ Fidelity of  $U_{dip}$ with ideal $\pi_y$ and the simulated optimal control (OC) $\pi_y$, i.e.,  implemented by the OC MW pulses with the parameters listed in Table \textcolor{blue}{III} in the End Matters. 
\label{fig:FidU} }
\end{figure}

In Fig. \ref{fig:FidU} we show the results by simulation to check the fidelity of the DCE $U_{dip}$ implemented by the gate sequence in Fig. \textcolor{blue}{3} (a) in the main text. With the ideal $\pi_y$ to the 
$^{15}\mathrm{N}$, we obtain the fidelity almost approaching to 1, shown as the blue curve. When we replace the ideal $\pi_y$ by the operation implemented by the MW pulses with the parameters listed in Table \textcolor{blue}{III} in the End Matters
, we obtain the fidelity shown as the red curve, with average value $>0.92$. 

\begin{figure}[t]
\centering{}\includegraphics[width=1\columnwidth]{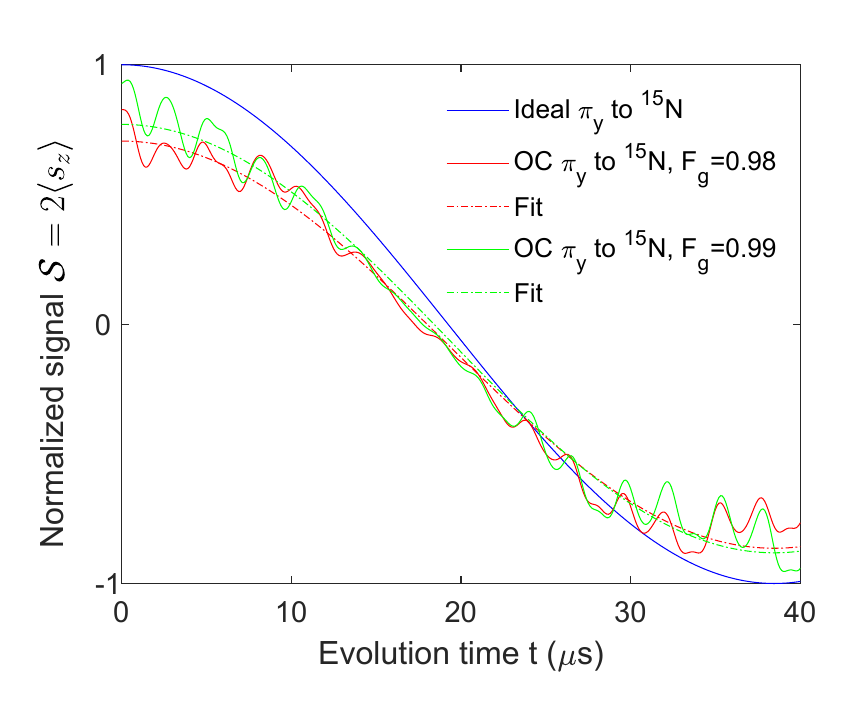}
\caption{The detected coherence by simulating Fig. \ref{coupling} (a) in the main text. The corresponding rabi frequencies are $\Omega_{F_G=0.98} = 15 ~\mathrm{MHz}$ and $\Omega_{F_G=0.99} = 30 ~\mathrm{MHz}$
\label{fig:cohrence} }
\end{figure}

In Fig. \ref{fig:cohrence}, we show the detected coherence by simulation with the ideal  $\pi_y$ and the simulated OC $\pi_y$, with the fit by 
\begin{equation}
    S^{OC}(t)=a S^{th}(t) +b \label{fit_OC}
\end{equation}
with $a=0.78$ and $b=-0.08$. 
From the comparison of the fitted $a=0.78$ with the ideal gate ($a=1$) we can estimate that each $\pi_y$ operation corresponds to $4.4\%$ error.  

The difference between the ideal case and the OC pulse sequence comes from the infidelity of $2\%$ in designing the $\pi_y$ operation. By simulation, we find that infidelity can be reduced by increasing the Rabi frequency of the control MW pulses. 

\subsection{Decoupling $^{15}\mathrm{N}$ in NV-NV pair 1} \label{SM:decoupl_NV_pair1}
\begin{figure}[b]
\centering{}\includegraphics[width=1\columnwidth]{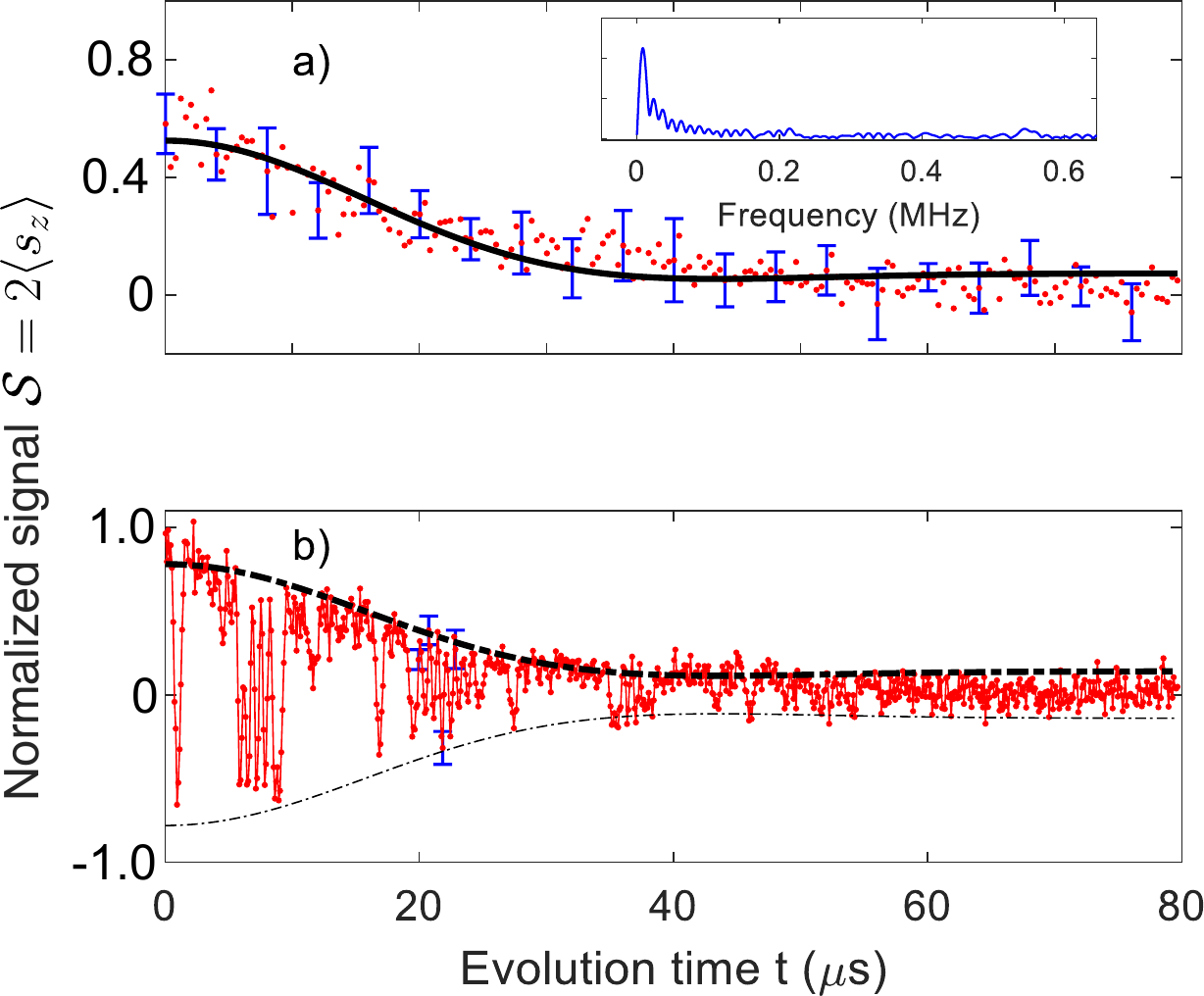}
\caption{(a) Experiment results obtained in NV-NV pair 1 using the pulse sequences in Fig. \textcolor{blue}{3} in the main text. (b) The same as (a), while the $\pi_y$ operations to $^{15}\mathrm{N}$ are deactivated. The inset shows the spectrum obtained by FFT from the signal in (a).
\label{couplingRes1} }
\end{figure}

In Fig. \ref{couplingRes1} (a), we show another experimental result of decoupling $^{15}\mathrm{N}$ in NV-NV pair 1 using the pulse sequence shown in the main text Fig.\textcolor{blue}{3}. In the inset, we show the  spectrum obtained by the FFT from the data in (a). The frequency of the peak is measured as $\nu_{dip}=7.3$ kHz, with linewidth about $10$ kHz coming from $T_2$. Therefore we can estimate the the dipolar coupling $A_{dip}=2\nu_{dip}=14.6$ kHz.   
From the DEER sequence as mentioned in \ref{SM:DEER_pair} the observed coupling strength was not resolvable inside of the $T_2$.
But still from this pair we can reproduce the efficiency of the suppression of the nuclear spin by the additional $\pi_y$ on $^{15}\mathrm{N}$.
We use the function in Eq. \textcolor{blue}{9} in the main text to fit the data in Fig. \ref{couplingRes1} (a), and obtain $T_2=29$ $\mu$s,  $b=b_5=0.074$ and $a=a_5=0.64$. As comparison, in 
 Fig. \ref{couplingRes1} (b) shows the results without the echos to $^{15}\mathrm{N}$. In fitting the envelope of the signal, we use the same values of $A_{dip}$ and $T_2$, while optimize $b=b_6=\pm0.014$ and $a=a_6=\pm0.91$, corresponding the thick and thin dash-dotted curves. By comparing the curves in (a) and (b) the vanishing dips in (a) verifies the well decoupling of the hyperfine coupling from $^{15}\mathrm{N}$. Through calculating the ratio between the average of errors  in Fig. \ref{couplingRes1} (a) and maximal amplitude of the dips in Fig. \ref{couplingRes1} (b), we estimate that the hyperfine interaction from $^{15}\mathrm{N}$ is suppressed by about $95\%$.
 
\subsection{Estimation of experimental fidelity of operation $\pi_y$ to $^{15}\mathrm{N}$}\label{SM:pi_y_fidel_est}
 From the results shown in Table \textcolor{blue}{I} in the main text, we can estimate the experimental gate fidelity of the spin-echo ( operation $\pi_y$) to  $^{15}\mathrm{N}$. By comparison of the case (a) with (b), and   (c) with (d), we obtain the loss of $a$ caused by the echos to $^{15}\mathrm{N}$  
 \begin{eqnarray}
     \Delta a_{cd} &=& a_{3}-a_{4} = 0.09 \nonumber\\ 
     \Delta a_{ab} &=& a_{2}-a_{1} = 0.41.
 \end{eqnarray}
 We use the average of $\Delta a_{cd}$ and $\Delta a_{ab}$ to estimate the loss of $a$ caused by the 5 echos as have   
 \begin{eqnarray}
     \Delta a = \frac{\Delta a_{cd}+\Delta a_{ab}}{2}=0.25
 \end{eqnarray}
from which we obtain the loss by one $\pi_y$ operation as 5$\%$. Therefore we can estimate that the experimental fidelity of the $\pi_y$ operation is 95$\%$, with the assumption of linear error accumulation the error per gate. The main error source (4$\%$ gate error) might be the infidelity of $2\%$ of the OC pulse sequence, shown as Section \ref{SM:fid_U}. 
In an analogous way from the results shown in \ref{SM:decoupl_NV_pair1} the estimated gate fidelity of each $\pi_y$ to $^{15}\mathrm{N}$ in pair 1 is also 95$\%$.   

\bibliography{references}